\pdfoutput=1
\documentclass[a4paper,11pt]{article}
\usepackage{amsmath,amssymb}
\usepackage{xcolor}
\usepackage{graphicx,booktabs}
\usepackage[margin=1in]{geometry}
\usepackage{authblk}
\usepackage{natbib}
\usepackage{subcaption}
\usepackage{subfiles}

\def\mainonly{}
\newif\ifcombinesupp
\ifdefined\mainonly
  \combinesuppfalse
\else
  \combinesupptrue
\fi

\newif\ifneedmultibib
\ifcombinesupp\needmultibibtrue\fi
\ifSubfilesClassLoaded{\needmultibibtrue}{}
\ifneedmultibib
  \usepackage[resetlabels]{multibib}
  \makeatletter
  \def\@extra@binfo{@supp}
  \newcites{supp}{References}
  \def\@extra@binfo{}
  \makeatother
\fi

\usepackage{xr}
\makeatletter
\@ifpackagelater{xr}{2024/06/01}{}{\usepackage{xr-hyper}}
\makeatother
\usepackage[hidelinks]{hyperref}

\ifcombinesupp
\else
  \IfFileExists{supplementary.aux}{%
    \externaldocument[supp-][nocite]{supplementary}[]%
  }{%
\newlabel{supp-app:computation}{{S5}{26}{}{}{}}
\newlabel{supp-app:latent-scale}{{S2}{2}{}{}{}}
\newlabel{supp-app:rho-derivation}{{S3}{2}{}{}{}}
\newlabel{supp-app:simulation-generation}{{S5.4}{28}{}{}{}}
\newlabel{supp-app:simulation-rho}{{S4.5}{14}{}{}{}}
\newlabel{supp-app:survey-coding}{{S1}{1}{}{}{}}
\newlabel{supp-fig:supp-equal-class-sensitivity}{{S5}{7}{}{}{}}
\newlabel{supp-fig:supp-outcome-ppc}{{S4}{6}{}{}{}}
\newlabel{supp-fig:supp-zero-intercept-ppc}{{S3}{5}{}{}{}}
\newlabel{supp-sec:empirical-sensitivity}{{S4.2}{3}{}{}{}}
\newlabel{supp-tab:supp-coverage}{{S5}{13}{}{}{}}
\newlabel{supp-tab:supp-primary-fit}{{S2}{8}{}{}{}}
\newlabel{supp-tab:supp-sim-nde}{{S4}{12}{}{}{}}
  }%
\fi

\newcommand{\paperpanel}[4]{%
  \begin{subfigure}[t]{#1}%
    \centering
    \includegraphics[width=\linewidth]{#2}%
    \caption{#3}\label{#4}%
  \end{subfigure}%
}
\newcommand{\panelref}[2]{\ref{#1}\subref{#2}}

\makeatletter
\newcommand{\setupSupplementary}{%
  \setcounter{section}{0}%
  \setcounter{subsection}{0}%
  \setcounter{subsubsection}{0}%
  \setcounter{figure}{0}%
  \setcounter{table}{0}%
  \setcounter{equation}{0}%
  \renewcommand{\thesection}{S\arabic{section}}%
  \renewcommand{\thesubsection}{S\arabic{section}.\arabic{subsection}}%
  \renewcommand{\thesubsubsection}{S\arabic{section}.\arabic{subsection}.\arabic{subsubsection}}%
  \renewcommand{\thefigure}{S\arabic{figure}}%
  \renewcommand{\thetable}{S\arabic{table}}%
  \renewcommand{\theequation}{S\arabic{equation}}%
  \renewcommand{\theHsection}{S\arabic{section}}%
  \renewcommand{\theHsubsection}{S\arabic{section}.\arabic{subsection}}%
  \renewcommand{\theHsubsubsection}{S\arabic{section}.\arabic{subsection}.\arabic{subsubsection}}%
  \renewcommand{\theHfigure}{S\arabic{figure}}%
  \renewcommand{\theHtable}{S\arabic{table}}%
  \renewcommand{\theHequation}{S\arabic{equation}}%
  \def\@extra@b@citeb{@supp}%
  \def\@extra@binfo{@supp}%
  \let\@afterindentfalse\@afterindenttrue
  \setlength{\emergencystretch}{1em}%
  \pagestyle{plain}%
}
\makeatother

\newcommand{\independent}{\perp\mkern-9.5mu\perp}
\newcommand{\Normal}{\mathcal{N}}

\newfont{\rmm}{cmr10 at 11pt}
\rmm

\title{Hierarchical Dyadic Network Mediation Model\\ with Zero-Inflated Ordinal Friendship Transitions}

\author[1]{Chaewon Yoo}
\author[1]{Mireu Lee}
\author[1]{Gwanghee Kim}
\author[1]{Seungju Lee}
\author[2]{Minjeong Jeon}
\author[1]{Ick Hoon Jin}
\affil[1]{Department of Statistics and Data Science, Yonsei University. South Korea.}
\affil[2]{School of Education and Information Studies, University of California, Los Angeles. USA.}
\date{}

\begin{document}
\maketitle

\begin{abstract}
Seating arrangements at school entry can shift friendships among new students, which may in turn influence health behaviors such as drinking. Existing network mediation models take actors or networks as the unit of analysis. We develop a hierarchical dyadic network mediation model for student pairs in which a zero-inflated ordinal network model measures friendship transitions. Friendship observed at two waves yields four transition categories that separate formation from maintenance. The mediator is the continuous latent friendship response that underlies these categories. This response includes an inner product of latent student positions to account for the dependence among pairs that share a student. An additional-zero component accommodates the high prevalence of persistent non-friendship, which may arise from different underlying processes, such as limited opportunities for interaction. We apply the model to longitudinal classroom data from Hungarian secondary schools and use hierarchical priors to capture classroom-specific effects and between-classroom variation. Under the assumed category ordering, deskmate pairs show a positive shift in the latent friendship response, whereas the indirect effect on joint drinking is small and uncertain. Simulations that vary the category distributions and the level of zero inflation assess effect recovery. 
\end{abstract}

\newpage

\section{Introduction}
\label{sec:introduction}

Social network analysis helps explain how relationships form and how they relate to individual behavior. During adolescence, friendships and health behaviors such as drinking and smoking can shape one another. Adolescents may choose friends with similar habits and may also change their own habits in response to the behavior of their friends \citep{steglich2010dynamic, osgood2013peers}. For drinking, longitudinal studies of adolescent friendship networks report that having friends who drink is associated with later drinking of the adolescent, including its onset \citep{burk2012alcohol, giletta2012friendship, light2013onset}. Classroom seating is one condition that can change who becomes friends. It gives particular students repeated opportunities to interact, which may matter most in a new environment where students have few established ties. In a randomized classroom experiment in Hungary, \citet{rohrer2021proximity} found that students in grades 3--8 who were assigned to sit together were more likely to nominate each other as best friends at follow-up. These findings motivate examining changes in friendship as a pathway from classroom seating to later drinking.

Mediation analysis examines how an exposure affects an outcome through an intermediate variable called a mediator. For example, sitting together could change the relationship between two students, and that change could affect their subsequent drinking. The indirect effect is the part of the total effect that operates through the mediator, and the direct effect is the part that does not \citep{pearl2001direct,imai2010general}. Regression-based mediation analysis traditionally combines a model for the mediator given the exposure with a model for the outcome given the exposure and the mediator \citep{baron1986moderator,mackinnon2007mediation}. Counterfactual definitions of these effects do not depend on the regression models used for estimation, although their causal interpretation requires identification assumptions \citep{robins1992identifiability,imai2010identification}. 

When a mediation model includes a friendship network, as the pathway or elsewhere in the model, one must decide which feature of the network enters the analysis. Most previous studies represent the network through latent variables of two kinds. The first kind is latent group membership, a representation in which each actor belongs to one or more unobserved groups that structure tie formation. \citet{sweet2019modeling} used a parameter of a hierarchical mixed-membership stochastic blockmodel that measures subgroup insularity in each network as the mediator of a network-level intervention. \citet{hayes2025estimating} estimated latent social group memberships from spectral embeddings and defined natural effects with these memberships as mediators. The second kind is a latent position in a low-dimensional space, a representation that captures network properties such as transitivity and accounts for dependence among ties \citep{hoff2002latent}. \citet{liu2021social} used the latent coordinates of individuals as mediators between their characteristics and an outcome. \citet{che2021network} used eigenvectors from a model-based eigenvalue decomposition, and \citet{di2022networks} extended mediation through latent positions to generalized linear models. At the network level, \citet{sweet2022hierarchical} used the dispersion of latent positions as a mediator.

Apart from these latent variable models, \citet{duxbury2024micromacro} studied how a network selection process affects individual, group, or organizational outcomes indirectly through a network statistic such as centrality. The selection process is specified in a dyad-level network model, whereas the mediator and the outcome are measured above the dyad level, for nodes, subgroups, or networks. Studies built on latent space models take the actor or the network as the unit of analysis. To our knowledge, these studies use a single observed network, or they analyze networks from several time points wave by wave or compare them across waves.

Our model builds on the latent space approach and takes the pair of students, or dyad, as the unit of analysis. A deskmate relationship and a friendship are both relations between two specific students and any effect of deskmate exposure on friendship appears as a change in that relation from one wave to the next. For each pair, we define deskmate as an exposure, a latent friendship response as the mediator, and joint drinking as the outcome, which occurs when both students meet the drinking criterion at the second wave. Friendship observed at two waves distinguishes formation, maintenance, dissolution, and persistent non-friendship, categories that earlier studies of adolescents have reported \citep{beek2024friendship, liu2021physical}. Drinking similarity may relate differently to forming a new friendship than to maintaining an existing one \citep{cheadle2013alcohol, schaefer2021friendship}. 
We use these transitions as ordinal measurements of a continuous latent friendship response that represents a dyad's propensity toward higher-ranked friendship transitions under a specified ordering. Rather than measuring friendship strength or change alone, the latent response summarizes different aspects of friendship dynamics, including formation, maintenance, and dissolution. Unlike studies that use the latent coordinates of individual students as mediators, we use the positions to adjust for the relational structure of the classroom. The inner product of the positions of the two students \citep{hoff2005bilinear} enters the mean of the pair-level response and the shift associated with deskmate exposure is estimated conditional on it. Because the position of a student appears in every pair that includes that student, the inner product also induces dependence among the latent responses of pairs that share a student.

Two further features of the data shape the model. First, persistent non-friendship can arise either from few opportunities to interact or from interaction without becoming friends. Zero-inflated models for count networks use a separate component to add probability to observations with no recorded interactions \citep{casiraghi2025empirical,lu2026zeroinflated}. We adapt this mixture principle to ordinal friendship transitions. An ordinary ordinal component links the continuous latent friendship response to the four transition categories, and a separate additional-zero component adds probability to persistent non-friendship. Second, students are nested within classrooms. The effect of deskmate exposure on friendship, the association of friendship with drinking, and the probability of persistent non-friendship may therefore differ across classrooms. The hierarchical models of \citet{sweet2019modeling} and \citet{sweet2022hierarchical} pool information across networks. Our hierarchy instead lets the pathways between the variables of a pair vary by classroom while borrowing strength through distributions shared by all classrooms. The additional-zero component also has classroom-specific intercepts.

Our aim is to examine how deskmate exposure relates to subsequent joint drinking through the latent friendship response. We develop a hierarchical dyadic mediation model in which the inner product of the latent positions of two students represents the relational structure within a classroom. Controlling for latent network structure and observed dyadic covariates, we estimate how deskmate exposure shifts the latent friendship response and the indirect effect that corresponds to this shift. The mediator and outcome models are estimated jointly so that the uncertainty in measuring friendship carries into the estimated effects. We define natural direct, indirect, and total effects as differences in joint-drinking probabilities and obtain them by posterior g-computation. Upper-level contrasts evaluate the natural effects at the means of the classroom coefficient distributions and standardize them over the observed pairs.

The remainder of this article is organized as follows. Section~\ref{sec:data} describes the RECENS Wired into Each Other data, the analysis sample, and the survey measures. Section~\ref{sec:background} introduces latent network models, ordinal probit models for friendship measurement, and mediation analysis. Section~\ref{sec:framework} specifies our hierarchical dyadic network mediation model, defines the natural effects, and describes joint Bayesian estimation. Section~\ref{sec:application} presents the empirical analysis, including sensitivity to correlated mediator and outcome disturbances. Section~\ref{sec:simulation} assesses effect recovery across different ordinal measurement conditions and levels of zero inflation. Section~\ref{sec:discussion} discusses the findings.

\section{The RECENS \emph{Wired into Each Other} Data Description}
\label{sec:data}

The RECENS \emph{Wired into Each Other} study followed students in Hungarian secondary schools over four waves from 2010 to 2013 \citep{voros2022wired,voros2024studying}. Using RECENS, \citet{rado2024inequalities} examined the joint evolution of friendships and smoking or drinking in relation to socioeconomic differences. Students reported whom they sat beside, their friendships, and their own alcohol use. Teachers reported how seats were assigned in their classrooms. These reports link seating proximity and changes in friendship to the drinking status of the same two students.

We use the first two waves, W1 (October to November 2010) and W2 (April 2011), both collected during the first year of secondary school \citep{voros2024studying}. Adjacent waves suit this exposure because the influence of W1 seating is likely to weaken over time. In the randomized experiment, seats were assigned for one semester and friendship was measured at the start of the next semester \citep{rohrer2021proximity}. This time scale is similar to the interval between W1 and W2 in our data. The mediator is measured by the friendship transition between W1 and W2. The W1 status in this transition comes from the same survey as the exposure and only the W2 status is observed after the exposure. The same measurement applies to any dyadic data with two waves. The drinking analysis focuses on pairs with different drinking statuses at W1. For these pairs, joint drinking at W2 indicates whether the pair converges on drinking.

\begin{figure}[htb!]
\centering
\paperpanel{\linewidth}{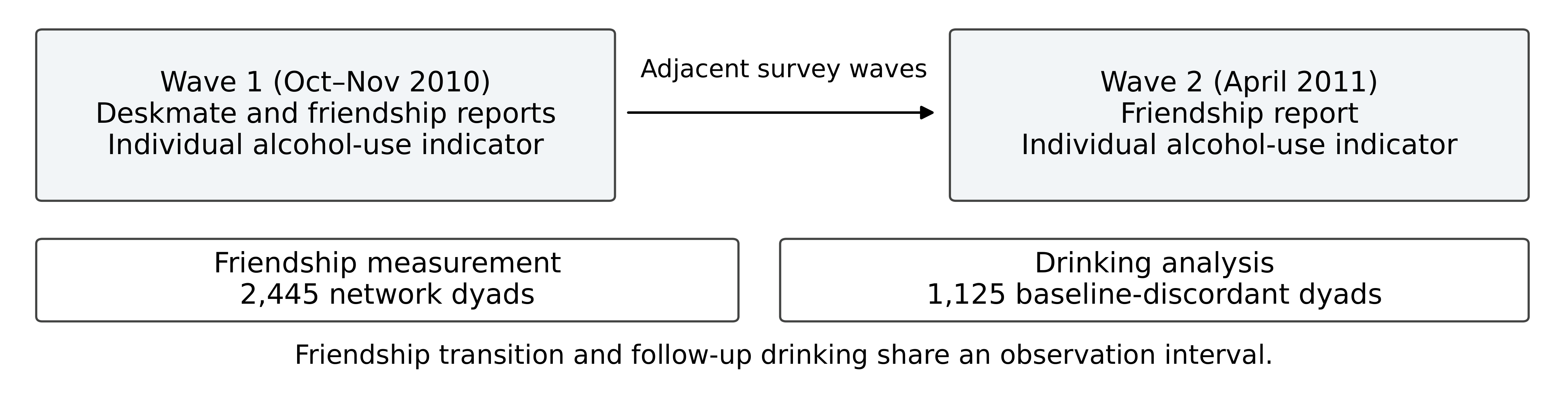}{Observation waves and analysis sets}{fig:study-design-waves}
\par\smallskip
\paperpanel{\linewidth}{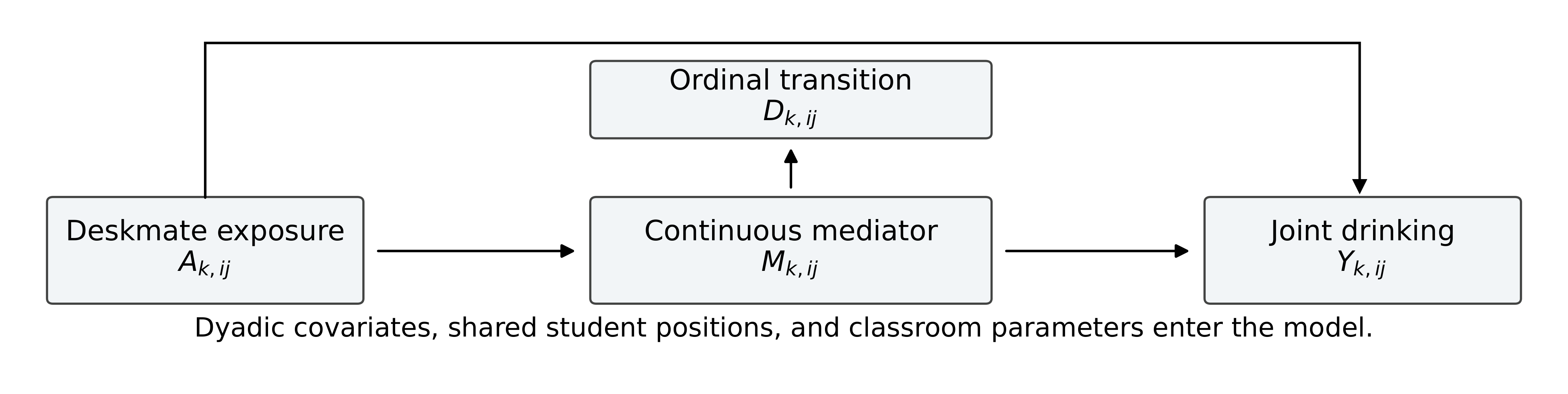}{Modeled dyadic pathway}{fig:study-design-pathway}
\caption{Study design. (a) Observation waves and analysis sets for friendship measurement and joint drinking. (b) Modeled dyadic pathway from W1 deskmate exposure through the latent friendship response to W2 joint drinking. The friendship transition and follow-up drinking share an observation interval.}
\label{fig:study-design}
\end{figure}

We analyzed classrooms in which the W1 teacher questionnaire indicated teacher-assigned seating. Eligible students participated in and were present at both waves and had the required individual responses. We excluded four further classrooms whose outcome dyads included no joint-drinking events or fewer than three deskmate pairs. The resulting sample comprised 241 students in 12 classrooms from four schools. Class~01 belongs to school S2, Classes~02--05 to S3, Classes~06--09 to S5, and Classes~10--12 to S7. The friendship analysis used all 2,445 within-classroom pairs, and the drinking analysis used the 1,125 pairs with discordant W1 drinking status. Figure~\ref{fig:study-design} shows how the observation waves and analysis sets enter the model and Supplementary Section~\ref{supp-app:survey-coding} gives the sample filters and item coding.

A pair was classified as deskmates if either student reported usually sitting beside the other in class at W1. At each wave, a pair was classified as friends if either student rated the other in the highest friendship category or nominated the other as someone with whom they spent free time \citep{voros2022wired}. We applied the same drinking criterion at both waves and classified students who reported drinking occasionally or at least once a week as drinkers. A pair in the drinking analysis set had a positive outcome when both students met this criterion at W2.

\begin{figure}[htb!]
\centering
\paperpanel{.94\linewidth}{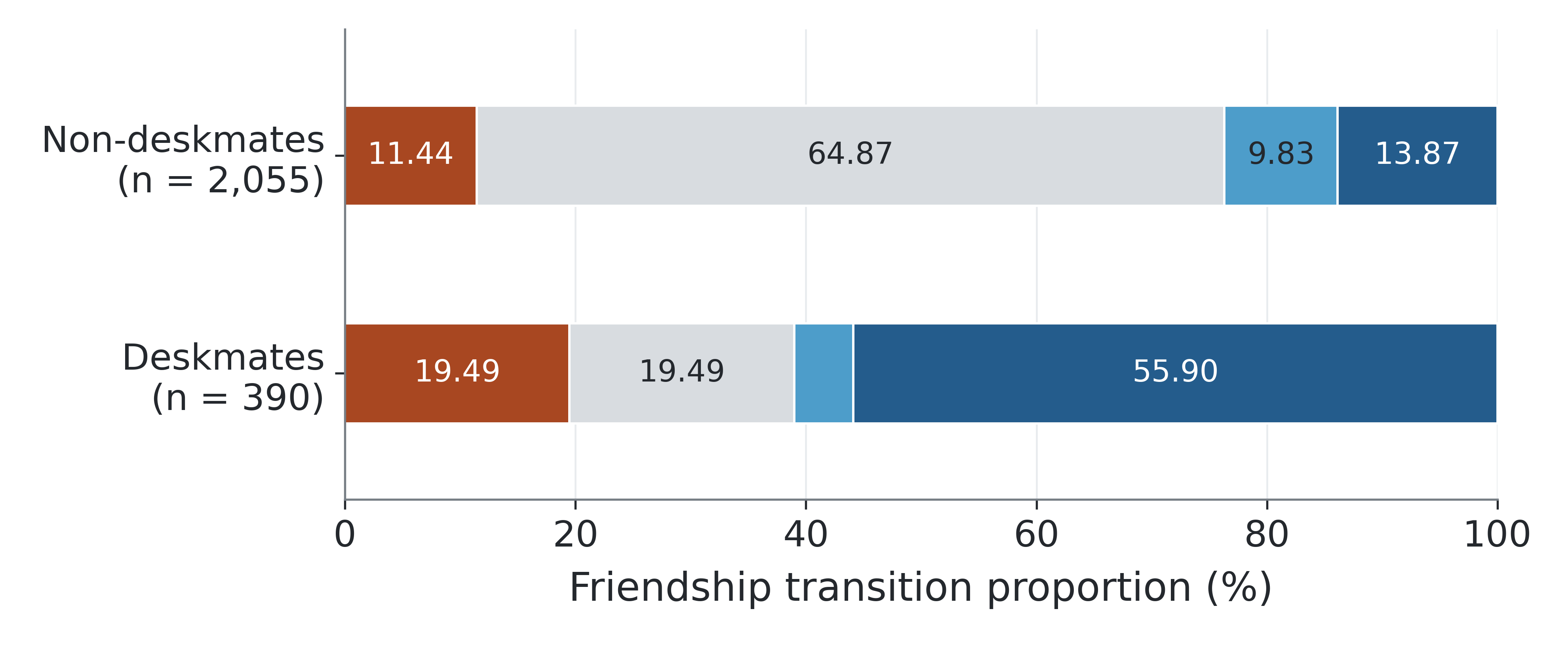}{Observed friendship transitions}{fig:observed-patterns-friendship}
\par\smallskip
\includegraphics[width=.72\linewidth]{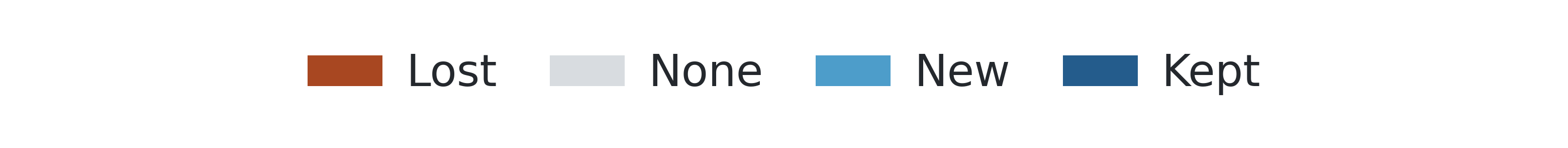}
\par\smallskip
\paperpanel{.94\linewidth}{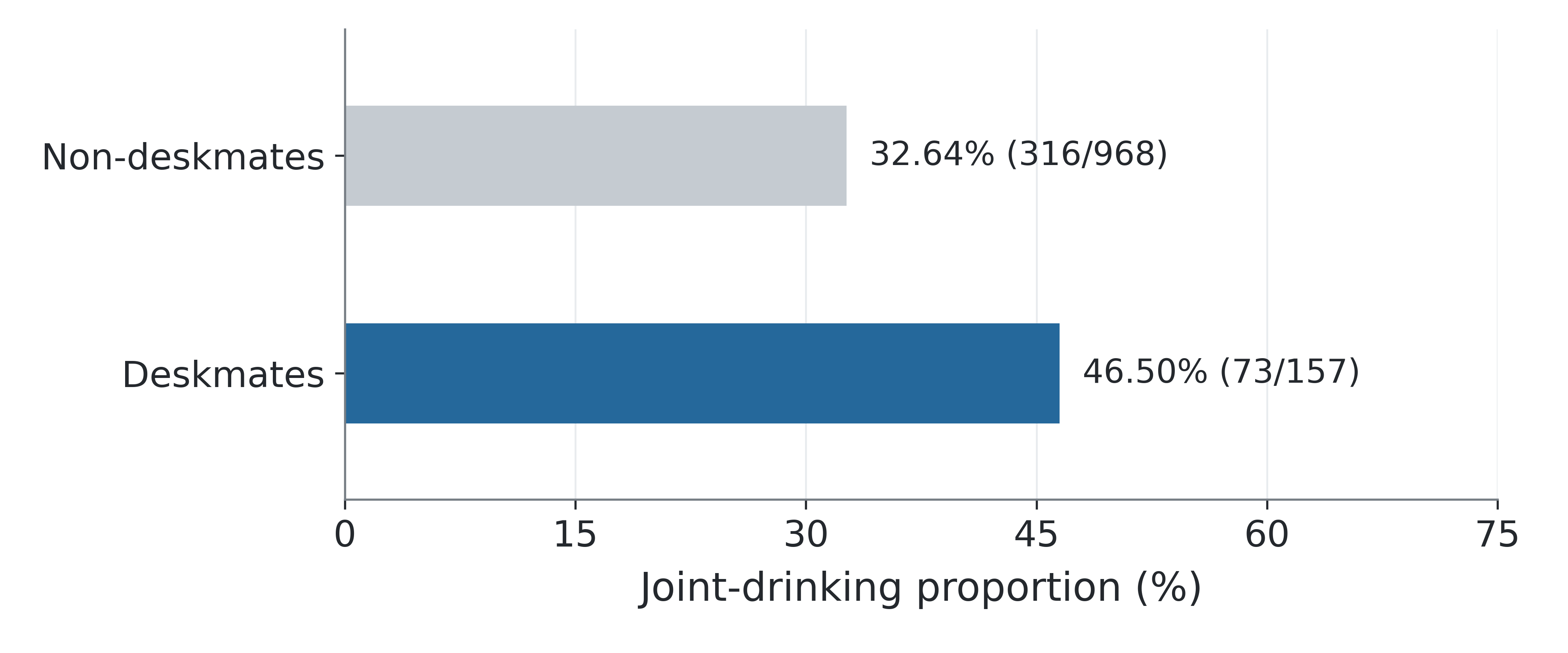}{Observed W2 joint drinking}{fig:observed-patterns-drinking}
\caption{Observed patterns by W1 deskmate exposure. (a) Friendship-transition proportions among all network dyads; the New proportion among deskmates is 5.13\% (20 of 390). (b) W2 joint-drinking proportions among dyads with discordant W1 drinking status. The results are descriptive, before model adjustment.}
\label{fig:observed-patterns}
\end{figure}

As shown in Figure~\ref{fig:observed-patterns}, the descriptive results illustrate the two model components. Among all network dyads, persistent non-friendship occurred in 76 of 390 deskmate pairs (19.49\%) and in 1,333 of 2,055 other pairs (64.87\%) (Figure~\panelref{fig:observed-patterns}{fig:observed-patterns-friendship}). Among baseline-discordant pairs, joint drinking was observed in 73 of 157 deskmate pairs (46.50\%) and in 316 of 968 other pairs (32.64\%) (Figure~\panelref{fig:observed-patterns}{fig:observed-patterns-drinking}). These contrasts are observed proportions before adjustment.

We adjusted for four dyadic covariates: same gender, same ethnicity, same own-room status, and acquaintance before secondary school. The first three indicate whether the two students reported the same attribute. The fourth indicates that either student reported knowing the other before entering secondary school. Same gender and same ethnicity describe similarity between students and similarity on these characteristics was associated with reciprocated friendship in a randomized seating experiment \citep{rohrer2021proximity}. Friendship selection and influence have also been studied in relation to adolescent alcohol use \citep{osgood2013peers}. Same own-room status and acquaintance before secondary school were included for a reason specific to this analysis. They describe similarity in family background and an earlier relationship, both of which may be related to seating decisions and to later friendship.

We compared covariate distributions in the final drinking sample using unadjusted standardized mean differences \citep{austin2009balance}. For each candidate covariate, we pooled eligible pairs with valid responses across classrooms and divided the difference in group means by the square root of the mean within-group variance. The absolute differences for same gender and prior acquaintance were 0.5705 and 0.4642, and those for same ethnicity and same own-room status were 0.0738 and 0.0594. Gender and prior acquaintance may have been relevant to the seating decisions of teachers. All four variables were included in the latent response, additional-zero, and outcome regressions because of their possible relationships with friendship and drinking. The first two differences are large, and the natural-effect contrasts rely on adjusting for them. The adjustment controls only for measured similarity and prior acquaintance and not for other considerations that may have entered seating decisions.

\section{Background}
\label{sec:background}

\subsection{Latent Space Models and Ordinal Friendship Measurement}

A symmetric adjacency matrix $\mathbf{F}_t$ represents an undirected binary network at wave $t$, with $F_{ij,t}=1$ when actors $i$ and $j$ are connected. Its $\binom{n}{2}$ distinct entries describe pairs of actors and each actor contributes to several entries. Latent space models capture this shared structure by assigning a low-dimensional position to each actor and modeling the relation between two actors as a function of their positions \citep{hoff2002latent}. In a distance model, the probability of a tie depends on the Euclidean distance between the two positions:
\begin{equation*}
 F_{ij,t}\mid\mathbf{u}_i,\mathbf{u}_j\sim\operatorname{Bernoulli}(p_{ij,t}),\qquad
 \operatorname{logit}(p_{ij,t})=\kappa-\|\mathbf{u}_i-\mathbf{u}_j\|,
\end{equation*}
and closer positions increase the modeled propensity for a tie. Bilinear models instead use an inner product \citep{hoff2005bilinear, hoff2009multiplicative}:
\begin{equation*}
 \mathbf{u}_i^\top\mathbf{u}_j=\sum_{r=1}^{d}u_{ir}u_{jr}.
\end{equation*}
The inner product depends on the direction and magnitude of the two vectors and a larger inner product implies a higher probability of a tie. However, latent space models of both forms have an identifiability limitation. A rotation or reflection of all positions by an orthogonal matrix $\mathbf{Q}$ with $\mathbf{Q}^\top\mathbf{Q} = \mathbf{I}_d$ preserves every inner product, since $(\mathbf{Q}\mathbf{u}_i)^\top(\mathbf{Q}\mathbf{u}_j) = \mathbf{u}_i^\top\mathbf{u}_j$. The latent positions are therefore not uniquely defined, and the coordinate axes have no intrinsic interpretation. Our analysis uses the inner product of the two positions in a dyad rather than the positions themselves, and inner products are unaffected by this transformation.

To use repeated network observations, we record the friendship transition of each pair. A friendship at the second wave may be new or maintained and a non-friendship at the second wave may reflect dissolution or persistent non-friendship. Models for network change likewise treat the formation of ties separately from their persistence. The separable temporal exponential random graph model \citep{krivitsky2014separable} gives each its own parameters and \citet{paul2013bayesian} modeled the state of a student pair at the next wave given its previous nomination status. \citet{sewell2015latent} let latent positions move over time and modeled the binary friendship at each wave. We treat these four transitions as distinct categories and connect them to a continuous latent response through an ordinal probit model. Thresholds partition the latent response into intervals and each interval corresponds to one observed category \citep{albert1993bayesian}. The observed transition thus serves as a measurement of the latent response, and the latent response can enter the mediation model \citep{muthen2015causal, albert2016latent, varacca2025latently}.

In a zero-inflated model, an observed zero can arise from an ordinary response process or from an additional mixture component \citep{lambert1992zero}. The same structure has been used for counts in network data \citep{casiraghi2025empirical, lu2026zeroinflated} and excess observations at an endpoint or at an interior category of an ordinal response \citep{harris2007zero, bagozzi2012middle, brooks2012inflated}. In the proposed model, the inflation category is the interior category for persistent non-friendship. We call an observation generated by the additional component a structural zero and one generated by the ordinary ordinal component an ordinal zero. Both components yield the same recorded transition, and component membership is latent.

\subsection{Bayesian Mediation with Classroom-Specific Pathways}

\begin{figure}[htb!]
\centering
\includegraphics[width=.9\linewidth]{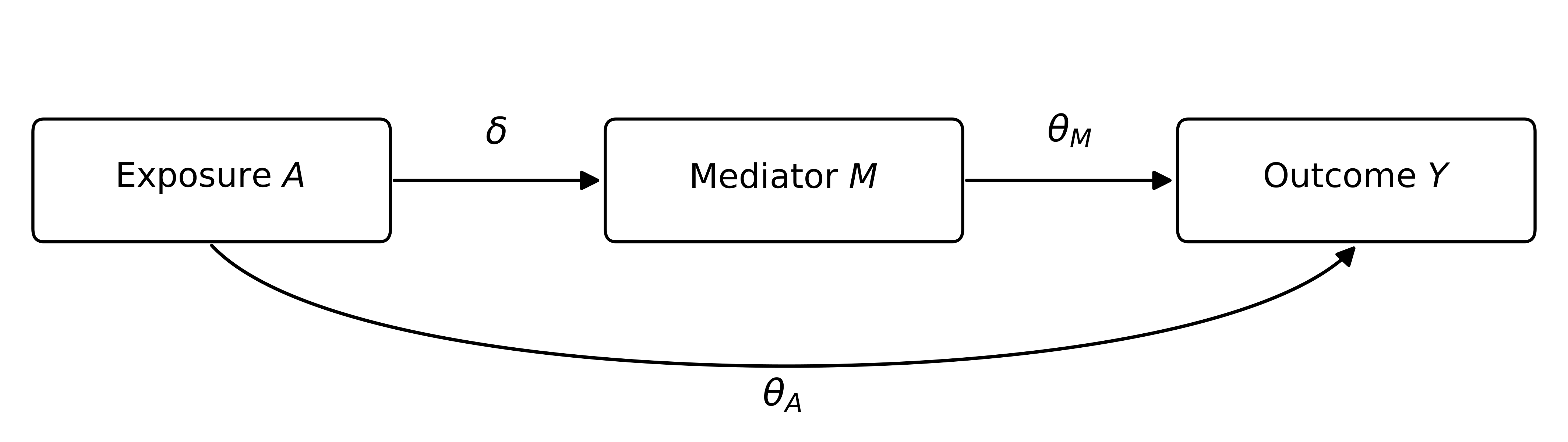}
\caption{Paths in the linear mediation model in \eqref{eq:background-simple-mediation}. The indirect component is $\delta\theta_M$ and the direct component is $\theta_A$.}
\label{fig:simple-mediation}
\end{figure}

A linear mediation model is a starting point for describing how an exposure $A$ relates to an outcome $Y$ through a mediator $M$ \citep{baron1986moderator, mackinnon2007mediation, yuan2009bayesian}. Suppressing covariates for illustration, we write
\begin{equation}\label{eq:background-simple-mediation}
\begin{split}
E(M\mid A)&=\alpha+\delta A\\
E(Y\mid A,M)&=\theta_0+\theta_A A+\theta_M M.
\end{split}
\end{equation}
Here $\delta$ is the coefficient of the exposure in the mediator model and gives the change in the mean of $M$ per unit change in $A$. The coefficient $\theta_M$ is the slope of $Y$ on $M$ at a given exposure, and $\theta_A$ is the coefficient of the exposure at a given mediator value. Figure~\ref{fig:simple-mediation} displays these coefficients as a path diagram. The indirect path runs from $A$ to $M$ and from $M$ to $Y$, and its contribution is the product $\delta\theta_M$. The direct path runs from $A$ to $Y$ with coefficient $\theta_A$. The sum $\theta_A+\delta\theta_M$ is the total coefficient of the exposure in this linear model. A causal interpretation of this decomposition requires identification assumptions \citep{imai2010general}.

Potential outcomes define direct and indirect contrasts for general outcome models \citep{robins1992identifiability, pearl2001direct, imai2010general}. Let $M(a)$ be the mediator under exposure $a$ and $Y(a,m)$ the outcome under exposure $a$ and mediator value $m$. The nested outcome $Y\{a,M(a')\}$ then indexes the outcome and mediator regimes separately. We use
\begin{align*}
 \mathrm{TE}&=E[Y\{1,M(1)\}-Y\{0,M(0)\}],\\
 \mathrm{NDE}(0)&=E[Y\{1,M(0)\}-Y\{0,M(0)\}],\\
 \mathrm{NIE}(1)&=E[Y\{1,M(1)\}-Y\{1,M(0)\}].
\end{align*}
where TE is a total effect, NDE is a natural direct effect, and NIE is a natural indirect effect. The direct effect changes the exposure while keeping the mediator regime at $a'=0$. The indirect effect changes the mediator regime while holding the exposure argument of the outcome at $a=1$. The total effect is the sum of the direct and indirect effects. 

With a binary outcome, these contrasts are risk differences. In a logistic regression, neither the product of conditional coefficients nor the change in the exposure coefficient after adding the mediator generally equals this risk difference \citep{imai2010general,vanderweele2010odds}. When the identification assumptions hold, g-computation obtains each risk by integrating the outcome probability over the mediator distribution and standardizing over the target observations \citep{robins1986new,keil2018bayesian}. 

Multilevel mediation models allow the pathway coefficients to vary across groups, which accommodates heterogeneity in the direct and indirect effects \citep{bauer2006conceptualizing}. In our setting, classroom-specific pathways address variation across classrooms, whereas shared student positions capture network dependence within a classroom \citep{sweet2013hierarchical, park2015bayesian}. A common hierarchical distribution partially pools the classroom coefficients. A joint posterior connects the friendship and outcome likelihoods through the latent mediator \citep{varacca2025latently}. Computing the contrasts within each posterior draw retains the dependence between the two fitted components and carries their uncertainty into the effect summaries.

\section{Analytical Framework}
\label{sec:framework}

This section presents the hierarchical dyadic network mediation model, in which the exposure, the mediator, and the outcome are defined for the same pair of students. Latent student positions account for the dependence among pairs within a classroom and upper-level distributions partially pool the classroom-specific coefficients. A measurement model links the observed friendship transitions to a continuous pair-level response and an outcome model relates that response to joint drinking. We first define the target dyads and the assumptions under which the natural effects have a causal interpretation. We then specify the two component models, define the mediation effects, and describe the joint Bayesian estimation.

\subsection{Study Setup and Causal Assumptions}
\label{sec:assumptions}

For classroom $k=1,\ldots,K$, let $n_k$ be the number of students and $\mathcal{E}_k=\{(i,j):1\leq i<j\leq n_k\}$ the set of unordered student pairs. The exposure $A_{k,ij}$ equals one when the pair is reported as deskmates at W1 and zero otherwise. The friendship indicators $F_{k,ij,1}$ and $F_{k,ij,2}$ describe the relationship of the pair at the two waves and determine the observed transition $D_{k,ij}$. We use $M_{k,ij}$ for the continuous latent friendship response that serves as the mediator and $Y_{k,ij}$ for the W2 joint-drinking outcome. The vector $\mathbf{C}_{k,ij}$ contains the observed dyadic covariates. Exposure, mediator, and outcome are thus defined for the same student pair.

We use all pairs in $\mathcal{E}_k$ to estimate the friendship model as a mediator model. The joint-drinking outcome is defined for the subset of pairs whose W1 drinking indicators differ. Let $B_{k,i,t}$ denote the drinking indicator for student $i$ at wave $t$. The outcome target set and the outcome are
\begin{equation} \label{eq:drinking-outcome}
\mathcal{R}_k = \{(i,j)\in\mathcal{E}_k : B_{k,i,1} \neq B_{k,j,1}\}, \qquad Y_{k,ij} = \mathbf{I}(B_{k,i,2} = B_{k,j,2}=1).
\end{equation}
A positive outcome requires the baseline non-drinker to meet the drinking criterion at follow-up and the baseline drinker to continue meeting it. We standardize every drinking contrast to the same $\mathcal{R}_k$. Pairs outside this set still inform the friendship transitions and the shared student positions.

Let $M_{k,ij}(a)$ denote the potential mediator under exposure $a$ and let $Y_{k,ij}(a,m)$ denote the potential outcome under exposure $a$ and mediator value $m$. Natural effects compare $Y_{k,ij}\{a,M_{k,ij}(a')\}$ for $a,a'\in\{0,1\}$, as introduced in Section~\ref{sec:background}. Each contrast changes the exposure of a pair while holding fixed its covariates, its latent positions, and the exposures of the other dyads. Averaging these comparisons over $\mathcal{R}_k$ defines the classroom target. 

The assumptions below connect these potential outcomes to the observed distributions and thereby give the effects a causal interpretation. In their independence statements, $\mathbf{H} = \{\mathbf{H}_{k,ij}\} = \{(k,\mathbf{C}_{k,ij},\mathbf{u}_{k,i},\mathbf{u}_{k,j})\}$ collects the covariates and relational configuration assumed to precede exposure in the working causal model and indices are suppressed \citep{imai2010identification}. Here $\mathbf{u}_{k,i}\in\mathbb{R}^d$ is the latent position of student $i$ in classroom $k$.
\begin{enumerate}
\item \textit{Well-defined interventions and consistency.} The exposure and mediator regimes have a well-defined meaning within the specified classroom configuration. If $A=a$, the realized mediator equals $M(a)$; if additionally $M=m$, the observed outcome equals $Y(a,m)$.

\item \textit{Conditional exposure exchangeability.}
Given $\mathbf{H}$, exposure is independent of the potential mediators and outcomes:
\begin{equation*}
 \{Y(a,m), M(a')\} \independent A \mid \mathbf{H}, \qquad a, a' \in \{0,1\}, \qquad m\in\mathbb{R}.
\end{equation*}
Thus, $\mathbf{H}$ must suffice to control the common causes of exposure with the mediator and with the outcome.

\item \textit{Mediator--outcome and cross-regime independence.}
The potential outcome is independent of the potential mediator given $\mathbf{H}$:
\begin{equation*}
Y(a, m) \independent M(a') \mid \mathbf{H}, \qquad a, a' \in \{0, 1\}.
\end{equation*}
This restriction covers the cross-regime comparisons used for natural effects and excludes exposure-induced mediator--outcome confounding \citep{imai2010identification}.

\item \textit{Positivity.}
Both exposure levels must be possible within the relevant values of $\mathbf{H}$ and the mediator values used in the natural-effect comparisons must lie within the corresponding outcome-model support.

\item \textit{No interference between dyads.}
Given $\mathbf{H}$, the potential mediator and outcome of a pair depend only on the exposure and mediator of that pair and not on those of other dyads in the classroom. The shared latent positions account for statistical dependence among friendship observations \citep{hoff2005bilinear} and do not model causal interference between dyads \citep{hudgens2008toward, aronow2017estimating, ogburn2024causal}.

\item \textit{Temporal ordering and selection.}
Exposure is the W1 deskmate report. The mediating response is measured by the friendship transition of the pair between W1 and W2 and the outcome is joint drinking at W2. The W1 status in this transition comes from the same survey as the exposure and only the W2 status is observed after the exposure. The pathway interpretation requires that drinking reported at W2 does not affect the transition. The W1 variables used to define and adjust the analysis population must also be appropriate baseline measures unaffected by the exposure contrast.

\item \textit{Measurement and outcome specification.}
Exposure affects the observed friendship transition only through $M$. Given exposure, $M$, and the covariates, the outcome does not depend further on the observed transition or on the latent positions, which relate to the outcome only through $M$.
\end{enumerate}

These assumptions specify the conditions under which the natural effects have a causal interpretation. In RECENS, the teacher report identifies a seating practice, and seating and baseline behavior are recorded at W1. The W2 drinking item records current drinking status and not its onset. The order of change in friendship and drinking within the interval is therefore not observed. The latent positions are estimated from friendship transitions that include the W2 network, and the position of a student enters every pair that includes that student. Treating the positions as pre-exposure structure assumes that seating does not change them, which is a substantive assumption underlying $\mathbf{H}$. We interpret the NDEs, NIEs, and TEs under the stated temporal, confounding, and measurement assumptions. The dyad-specific comparison holds the surrounding classroom configuration fixed. Its target therefore differs from that of an intervention that rearranges the seating of a whole classroom at once.


\subsection{Latent Network Model for Friendship Transitions}
\label{sec:latent-network}

We first connect the repeated friendship observations to the latent response that enters the drinking model. Each $F_{k,ij,t}$ belongs to an undirected binary network and the two waves distinguish dissolution, persistent non-friendship, formation, and duration. We call these transition categories Lost, None, New, and Kept, respectively, and code them as
\begin{equation*}
 D_{k,ij}=\begin{cases}
 -1,  & (F_{k,ij,1}, F_{k,ij,2}) = (1,0),\\
  0,  & (F_{k,ij,1}, F_{k,ij,2}) = (0,0),\\
  1,  & (F_{k,ij,1}, F_{k,ij,2}) = (0,1),\\
  2,  & (F_{k,ij,1}, F_{k,ij,2}) = (1,1).
 \end{cases}
\end{equation*}
The transition categories describe observed friendship trajectories rather than measured values of a continuous friendship scale. Ordinal latent measurement models connect ordered categories to a continuous latent variable through thresholds \citep{albert1993bayesian, varacca2025latently}. To apply this approach to friendship transitions, the ordinary component uses the ordering $\mathrm{Lost} < \mathrm{None} < \mathrm{New} < \mathrm{Kept}$. This ordering prioritizes the presence of friendship at follow-up while further distinguishing transitions according to their direction and persistence. We rank $\mathrm{Lost}$ below $\mathrm{None}$ to reflect the dissolution of an existing friendship and Kept above New to reflect the persistence of an established friendship. Under this specification, the continuous latent response represents a propensity toward higher-ranked friendship transitions rather than a direct measure of friendship strength or change. We recognize that formation, maintenance, and dissolution may represent distinct relational processes and that alternative orderings may be appropriate depending on the substantive research question. We call this the primary ordering and all results are interpreted under it unless stated otherwise.

We model the latent response $M_{k,ij}$ with the observed predictors of the dyad and the inner product of the positions $\mathbf{u}_{k,i},\mathbf{u}_{k,j} \in \mathbb{R}^d$ of its two students, where $d$ is the dimension of the latent space and each position is shared by all pairs containing that student \citep{hoff2005bilinear, hoff2009multiplicative}:
\begin{equation} \label{eq:latent-response}
\begin{split}
M_{k,ij} &= \alpha_k + \mathbf{u}_{k,i}^{\top}\mathbf{u}_{k,j} + \delta_k A_{k,ij} + \mathbf{C}_{k,ij}^{\top}\boldsymbol{\beta} + \varepsilon_{k,ij},\\
\varepsilon_{k,ij} &\sim \Normal(0,\phi^{-1}).    
\end{split}
\end{equation}
where $\alpha_k$ is a classroom intercept, $\boldsymbol{\beta}$ contains the common covariate coefficients, and $\phi$ is a shared precision. Holding positions and covariates fixed, changing exposure from zero to one shifts the conditional mean of $M$ by $\delta_k$. The inner product represents the part of the latent response that arises from the positions of the two students, and the residual represents the part specific to the pair.

The classroom intercepts and exposure shifts follow common normal distributions, and the student positions follow classroom-specific normal distributions:
\begin{equation*}
    \alpha_k \sim \Normal(\mu_\alpha, \tau_\alpha^2), \qquad \delta_k \sim \Normal(\mu_\delta, \tau_\delta^2), \qquad \mathbf{u}_{k,i} \mid \mathbf{m}_k, \boldsymbol{\Sigma}_k \sim \Normal_d(\mathbf{m}_k, \boldsymbol{\Sigma}_k).
\end{equation*}
where $\mu_\alpha$ and $\mu_\delta$ are the upper-level means and $\tau_\alpha^2$ and $\tau_\delta^2$ are the corresponding between-classroom
variances. The vector $\mathbf{m}_k \in \mathbb{R}^d$ and the matrix $\boldsymbol{\Sigma}_k \in \mathbb{R}^{d\times d}$ are the mean vector and
covariance matrix of the latent positions within classroom $k$. The distributions of $\alpha_k$ and $\delta_k$ share information across classrooms while allowing the regression relationships to differ. The position distribution describes students within each classroom and permits a different latent configuration for each network.

A separate component adds probability at None, building on inflated ordered-response models \citep{harris2007zero, brooks2012inflated}. Its indicator and mixing probability are
\begin{equation*}
\begin{split}
    &S_{k,ij} \sim \operatorname{Bernoulli}(\pi_{k,ij}), \qquad b_{\pi,k} \mid \sigma_\pi \sim \Normal(0, \sigma_\pi^2),\\
    &\operatorname{logit}(\pi_{k,ij}) = \mathbf{W}_{k,ij}^{\top}\boldsymbol{\gamma} + b_{\pi, k}, \qquad \mathbf{W}_{k,ij} = (1, \mathbf{C}_{k,ij}^{\top})^{\top}.
\end{split}   
\end{equation*}
where $\boldsymbol{\gamma}$ contains the common coefficients of the additional-zero component with intercept $\gamma_0$. The classroom deviation $b_{\pi,k}$ partially pools the classroom intercepts $\gamma_0 + b_{\pi,k}$ around $\gamma_0$ with between-classroom standard deviation $\sigma_\pi$, which has a half-normal prior. Exposure enters the mean of $M$ and does not enter the mixing probability. Given the covariates and model parameters, $S_{k,ij}$ is independent of $M_{k,ij}$ and does not enter the outcome model. The additional-zero component is therefore part of the measurement process rather than a separate pathway from exposure to joint drinking.

When $S_{k,ij}=1$, the observed category is $D_{k,ij}=0$ and the observation is a structural zero. When $S_{k,ij}=0$, thresholds determine the category from the continuous response \citep{albert1993bayesian} and an observed None is then an ordinal zero:
\begin{equation*}
D_{k,ij} = \begin{cases}
 -1, & M_{k,ij} \leq c_1,\\
  0, & c_1 < M_{k,ij} \leq c_2,\\
  1, & c_2 < M_{k,ij} \leq c_3,\\
  2, & c_3 < M_{k,ij}.
\end{cases}
\end{equation*}
With $c_0 = -\infty$ and $c_4 = \infty$, the interval for category $\ell$ is $(c_{\ell+1}, c_{\ell+2}]$. Combining this ordinary component with the additional-zero component gives
\begin{equation*}
\Pr(D_{k,ij} = \ell \mid \cdot) = \pi_{k,ij} \mathbf{1}(\ell = 0) + (1 - \pi_{k,ij}) \Pr(c_{\ell+1} < M_{k,ij} \leq c_{\ell+2} \mid \cdot).
\end{equation*}
The interval probability is evaluated under the normal mediator distribution in Equation \eqref{eq:latent-response}. For None, the expression becomes $\pi_{k,ij} + (1 - \pi_{k,ij})\Pr(c_1 < M_{k,ij} \leq c_2 \mid \cdot)$, which makes the two contributions explicit. The total probability of persistent non-friendship therefore differs from the additional-zero probability $\pi_{k,ij}$. For structural-zero observations, $M$ remains defined by the normal model and enters the outcome model without restriction to the ordinary None interval. Component membership and the latent response are inferred jointly with the other parameters. For these observations, the latent response represents the model-implied propensity toward friendship transitions under the ordinary ordinal process, rather than an observed or independently validated measure of friendship. Consequently, a high latent response for a structural-zero dyad should not necessarily be interpreted as evidence of strong interpersonal affinity or an unrealized friendship.

To set the location and scale convention for the latent response, we fix the finite thresholds at the standard-normal quartiles:
\begin{equation*}
(c_1, c_2, c_3) = \{\Phi^{-1}(0.25), 0, \Phi^{-1}(0.75)\}.
\end{equation*}
We estimate the precision $\phi$. The thresholds fix the origin and scale of the latent response and give equal widths to the two finite intervals. Category probabilities also depend on the mean, the precision, and the additional-zero probability. A different relative spacing changes the measurement model. Supplementary Section~\ref{supp-app:latent-scale} shows the equivalent location and scale transformations.

\subsection{Hierarchical Model for Drinking Outcomes}
\label{sec:outcome-model}

For $(i,j) \in \mathcal{R}_k$, the outcome records whether both students meet the drinking criterion at W2. The model combines a binary exposure, a continuous latent friendship response as a mediator, and a binary outcome:
\begin{equation} \label{eq:outcome}
\begin{split}
Y_{k,ij} \mid A_{k,ij}, M_{k,ij},\mathbf C_{k,ij}, \boldsymbol{\theta}_k &\sim \operatorname{Bernoulli}\{q_{k,ij}(A_{k,ij},M_{k,ij})\},\\
\operatorname{logit}\{q_{k,ij}(a,m)\} &= \theta_{0k} + \theta_{Ak}a + \theta_{Mk}m + \mathbf{C}_{k,ij}^{\top}\boldsymbol{\theta}_{Ck},\\
\boldsymbol{\theta}_k \mid \boldsymbol{\theta}, \boldsymbol{\Sigma}_\theta &\sim \Normal_q(\boldsymbol{\theta}, \boldsymbol{\Sigma}_\theta).
\end{split}
\end{equation}
where $q_{k,ij}(a,m)$ is the probability of joint drinking under exposure $a$ and latent response $m$. The vector $\boldsymbol{\theta}_k$ contains a classroom intercept and slopes for exposure, the mediator, and the covariates. The coefficient $\theta_{Mk}$ is the change in the log odds of joint drinking per unit of the latent response at a given exposure. The common multivariate normal distribution with upper-level mean vector $\boldsymbol{\theta}$ and between-classroom covariance matrix $\boldsymbol{\Sigma}_\theta$ partially pools these coefficients. The full latent response enters the outcome model, including its inner-product term and residual. Given $M$, exposure, covariates, and the parameters, the outcome likelihood factors over $\mathcal R_k$. Any further dependence between outcomes of dyads that share a student lies outside this conditional specification.

\subsection{Mediation Effect Definition}
\label{sec:effects}

For exposure regimes $a, a' \in \{0,1\}$, $a$ specifies exposure in the outcome model and $a'$ specifies the mediator distribution. Under the
assumptions in Section~\ref{sec:assumptions}, the mean nested potential outcome can be expressed using the mediator and outcome distributions specified in Equations \eqref{eq:latent-response} and \eqref{eq:outcome}. Holding the latent positions and covariates fixed, we integrate the outcome probability over the distribution of $M_{k,ij}(a')$ and average over the outcome dyads in $\mathcal{R}_k$:
\begin{equation}\label{eq:risks}
\Psi_k(a,a') = \frac{1}{|\mathcal{R}_k|} \sum_{(i,j)\in\mathcal{R}_k} E_{M_{k,ij}(a')}\!\left[q_{k,ij} \{a, M_{k,ij}(a')\}\right], \qquad a,a'\in\{0,1\}.
\end{equation}
The expectation is taken over the normal mediator distribution conditional on the model parameters, latent positions, and covariates. For example, $\Psi_k(1,0)$ evaluates the outcome probability under $A=1$ using the mediator distribution under $A=0$. The four risks describe the exposure and mediator regimes separately, which permits direct and indirect comparisons on a common probability scale. All four risks are standardized to the same observed dyads.

The classroom-specific NDEs, NIEs, and TE follow from differences between these risks:
\begin{equation}\label{eq:effects}
    \begin{split}
        \mathrm{NDE}_k(0) &= \Psi_k(1,0) - \Psi_k(0,0), \qquad \mathrm{NIE}_k(1) = \Psi_k(1,1) - \Psi_k(1,0),\\
        \mathrm{NDE}_k(1) &= \Psi_k(1,1) - \Psi_k(0,1), \qquad \mathrm{NIE}_k(0) = \Psi_k(0,1) - \Psi_k(0,0),\\
        \mathrm{TE}_k &= \Psi_k(1,1) - \Psi_k(0,0) =\mathrm{NDE}_k(0) + \mathrm{NIE}_k(1) = \mathrm{NDE}_k(1) + \mathrm{NIE}_k(0).
    \end{split}
\end{equation}
NDE(0) changes the exposure argument of the outcome while keeping the mediator regime at zero, whereas NIE(1) changes the mediator regime while keeping the exposure argument of the outcome at one. TE is the summation of these two effects. We emphasize these two components and retain the alternative NDE(1) and NIE(0) decomposition for comparison. Even without an exposure--mediator interaction in the logistic predictor, the two natural-effect decompositions can differ because the link is nonlinear. The probability differences require both the mediator distribution and the outcome model and the product $\delta_k\theta_{Mk}$ alone does not give the risk-difference NIE.

For an upper-level summary, let $q^{\mathrm U}_{k,ij}(a,m)$ be the outcome probability in Equation \eqref{eq:outcome} evaluated at the upper-level vector $\boldsymbol{\theta}$. We retain the baseline mediator distribution of each pair and use the common shift $\mu_\delta$, which gives
\begin{equation}\label{eq:upper-risks}
    \begin{split}
        M^{\mathrm U}_{k,ij}(a') &= M_{k,ij}(0) + \mu_\delta a', \qquad N_{\mathcal R} = \sum_{k=1}^{K} |\mathcal R_k|,\\
        \Psi_{\mathrm U}(a,a') &= \frac{1}{N_{\mathcal R}} \sum_{k=1}^{K} \sum_{(i,j)\in\mathcal R_k} E_{M^{\mathrm U}_{k,ij}(a')}
        \!\left[q^{\mathrm U}_{k,ij}\{a, M^{\mathrm U}_{k,ij}(a')\}\right].
    \end{split}
\end{equation}
Differences of $\Psi_{\mathrm U}$ in the order given by Equation \eqref{eq:effects} define the upper-level NDE, NIE, and TE. This estimand describes a common-coefficient contrast standardized to all observed outcome dyads.


The coefficient magnitudes depend on the scale of the latent mediator. An equivalent positive affine reparameterization of the model, including its prior, preserves the outcome risks and the natural contrasts. For posterior draws, it multiplies each pathway coefficient by a positive constant and therefore preserves the sign of the coefficient and whether its highest-density interval includes zero. 

\subsection{Bayesian Estimation and Posterior Inference}
\label{sec:estimation}

Joint inference connects friendship measurement and drinking through the latent responses. Let $\boldsymbol{\Omega}$ collect the parameters, hyperparameters, and the student positions, including the classroom deviations $b_{\pi,k}$ and their scale $\sigma_\pi$ with $\mathbf{U}_k$ containing the latent positions in classroom $k$. The measurement and mediator models use all dyads in $\mathcal{E}_k$, whereas the outcome likelihood uses $\mathcal{R}_k$. Then, the posterior distribution is
\begin{equation}
    \begin{split}
        p(\boldsymbol{\Omega}, \mathbf{M}, \mathbf{S} \mid \mathbf{D}, \mathbf{Y}, \mathbf{A}, \mathbf{C}) &\propto p(\boldsymbol{\Omega}) \prod_{k=1}^{K} \Bigl[p(\mathbf{D}_k \mid \mathbf{M}_k, \mathbf{S}_k) p(\mathbf{M}_k \mid \mathbf{A}_k, \mathbf{C}_k, \mathbf{U}_k, \alpha_k, \delta_k, \boldsymbol{\beta}, \phi)\\
        &\quad \times p(\mathbf{S}_k \mid \mathbf{W}_k, \boldsymbol{\gamma}, b_{\pi,k}) p(\mathbf{Y}_{k,\mathcal{R}_k} \mid \mathbf{A}_{k,\mathcal{R}_k}, \mathbf{M}_{k,\mathcal{R}_k}, \mathbf{C}_{k,\mathcal{R}_k}, \boldsymbol{\theta}_k)\Bigr].
    \end{split}
\end{equation}
The factorization identifies the observations that inform each component and the latent responses shared between them. For dyads in $\mathcal{R}_k$, the outcome likelihood contributes to the posterior update of $M$ as well as to the update of the outcome coefficients. For the remaining dyads, the update of $M$ uses the network response and the observed measurement restriction. The shared positions and regression parameters connect these responses within the same posterior.

We assign priors to the mediator regression, the additional-zero component, the latent-position distribution, and the outcome hierarchy and we use Markov chain Monte Carlo (MCMC) to sample from the joint posterior. The position covariance describes students within a classroom, whereas the outcome covariance describes variation in coefficients between classrooms. Given the other positions, the inner product is linear in the coordinates of one student, and a normal position prior therefore yields a normal full conditional for each position update \citep{hoff2005bilinear}. The regression coefficients in the mediator model also have normal full conditional distributions. P\'olya--Gamma augmentation gives a quadratic logistic likelihood for updating the outcome coefficients and the responses in $\mathcal{R}_k$ \citep{polson2013bayesian}. The $M$ update combines this likelihood with the Gaussian network response and is truncated to the observed interval when $S=0$ and untruncated when $S=1$. Blocks that can be sampled directly from their full conditional distributions are updated by Gibbs sampling \citep{gelfand1990sampling}. The additional-zero coefficients $\boldsymbol{\gamma}$, the classroom deviations $b_{\pi,k}$, and $\sigma_\pi$ have nonconjugate full conditional distributions and are updated by random-walk Metropolis--Hastings steps \citep{hastings1970monte}. Supplementary Section~\ref{supp-app:computation} gives the numerical prior specification and the update sequence.

Posterior g-computation evaluates the natural effects with the same retained joint draws \citep{varacca2025latently}. Within each posterior draw, we construct the counterfactual mediators for each $(i,j)\in\mathcal{R}_k$ as
\begin{equation*}
    \begin{split}
        M_{k,ij}(0) &= \alpha_k + \mathbf{u}_{k,i}^{\top}\mathbf{u}_{k,j} + \mathbf{C}_{k,ij}^{\top}\boldsymbol{\beta}
        + \widetilde\varepsilon_{k,ij},\\
        M_{k,ij}(1) &= M_{k,ij}(0) + \delta_k.        
    \end{split}
\end{equation*}
where $\widetilde\varepsilon_{k,ij}\sim\Normal(0,\phi^{-1})$ is a new mediator residual that is unrestricted by the observed friendship transition. The mediator draws integrate over the modeled distribution and are not restricted by the observed transition. For each joint draw, we calculate the four classroom risks in Equation \eqref{eq:risks} and the four common-coefficient risks in Equation \eqref{eq:upper-risks}. Differences of these risks give the posterior draws of the natural effects. We report their posterior means and 95\% highest posterior density (HPD) intervals estimated from the posterior draws \citep{chen1999monte}.

\section{Real Data Application}
\label{sec:application}

We fitted the model with two latent dimensions, fixed quartile thresholds, a shared precision parameter, and classroom-specific additional-zero intercepts. We ran four chains of 100,000 iterations each. After discarding the first 50,000 iterations of each chain, we retained every 20th draw, which gave 10,000 joint posterior draws. Rank-normalized $\widehat R$ values were below 1.01 for all monitored parameters except $\alpha_2$ and $\tau_\alpha$, which mixed more slowly ($\widehat R=1.0201$ and 1.0191, respectively) \citep{vehtari2021rank}.

\subsection{Friendship Pathways and Mediation Contrasts}

\begin{figure}[!htbp]
\centering
\setlength{\tabcolsep}{0pt}
\begin{tabular}{@{}cc@{}}
\begin{minipage}[t]{.5\linewidth}
\vspace{0pt}\centering
\paperpanel{\linewidth}{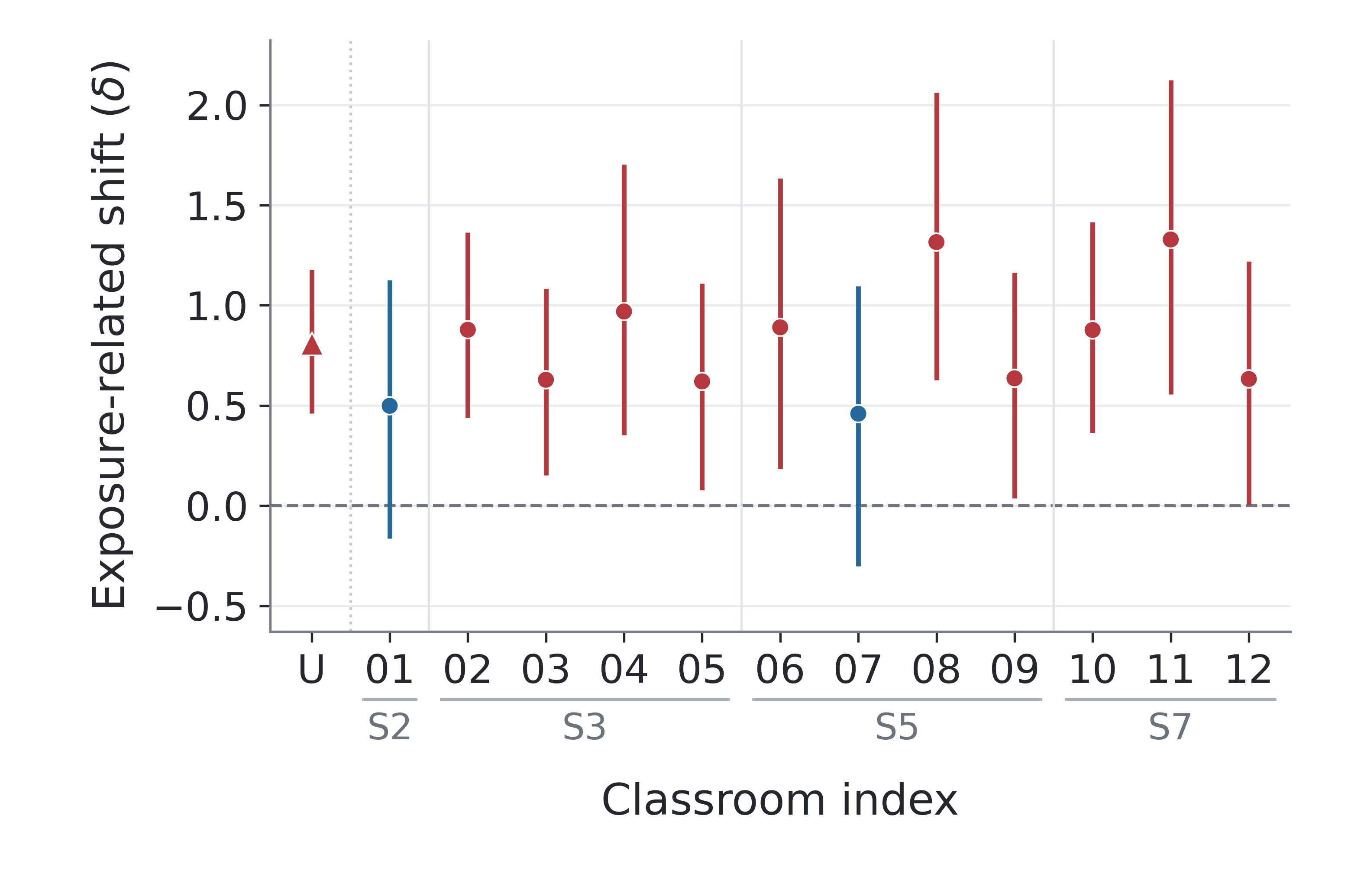}{Exposure-related shift}{fig:recens-components-effects-delta}
\par\smallskip
\paperpanel{\linewidth}{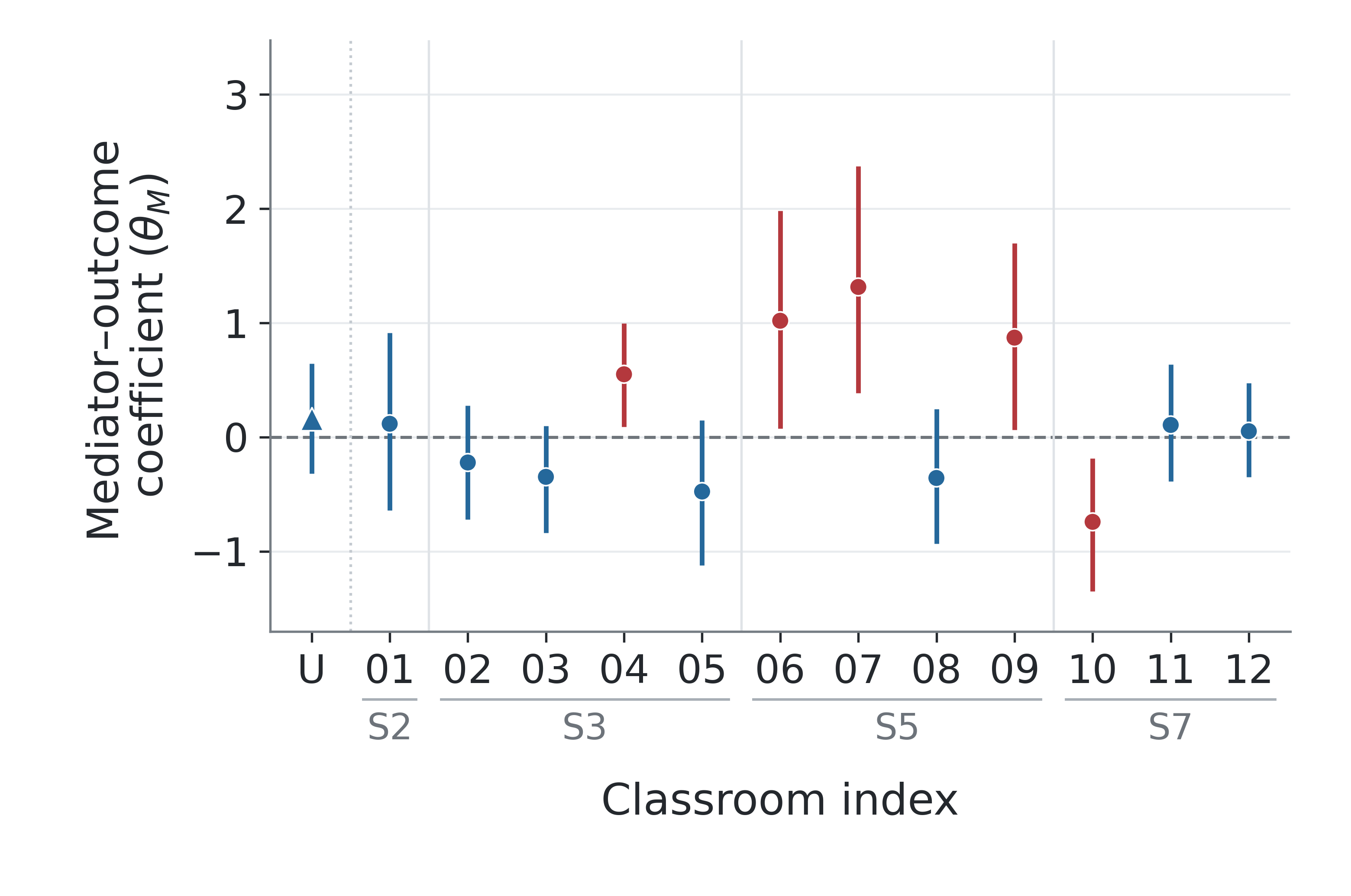}{Mediator--outcome coefficient}{fig:recens-components-effects-theta-m}
\par\smallskip
\paperpanel{\linewidth}{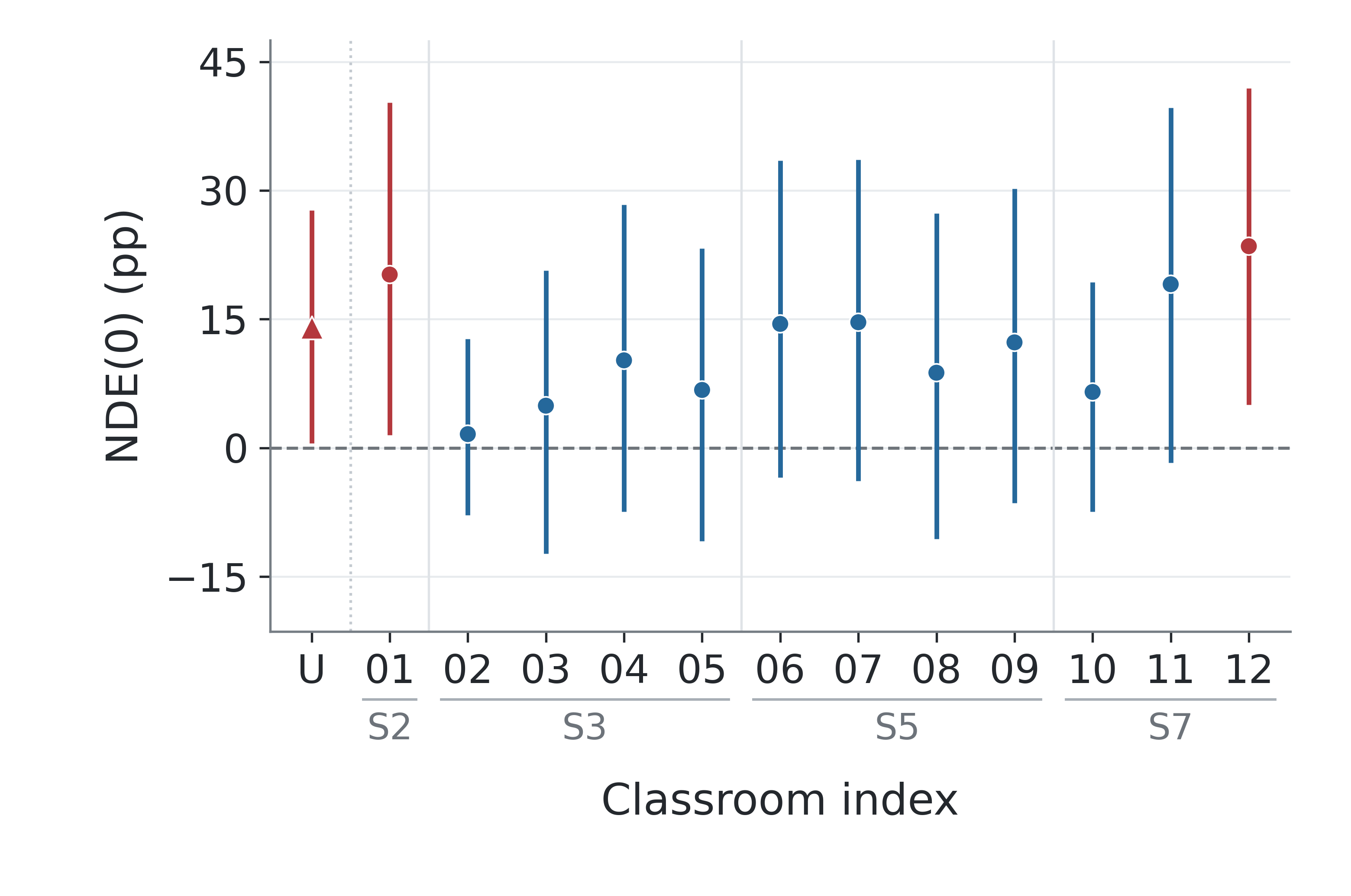}{Natural direct effect}{fig:recens-components-effects-nde0}
\end{minipage}
&
\begin{minipage}[t]{.5\linewidth}
\vspace{0pt}\centering
\paperpanel{\linewidth}{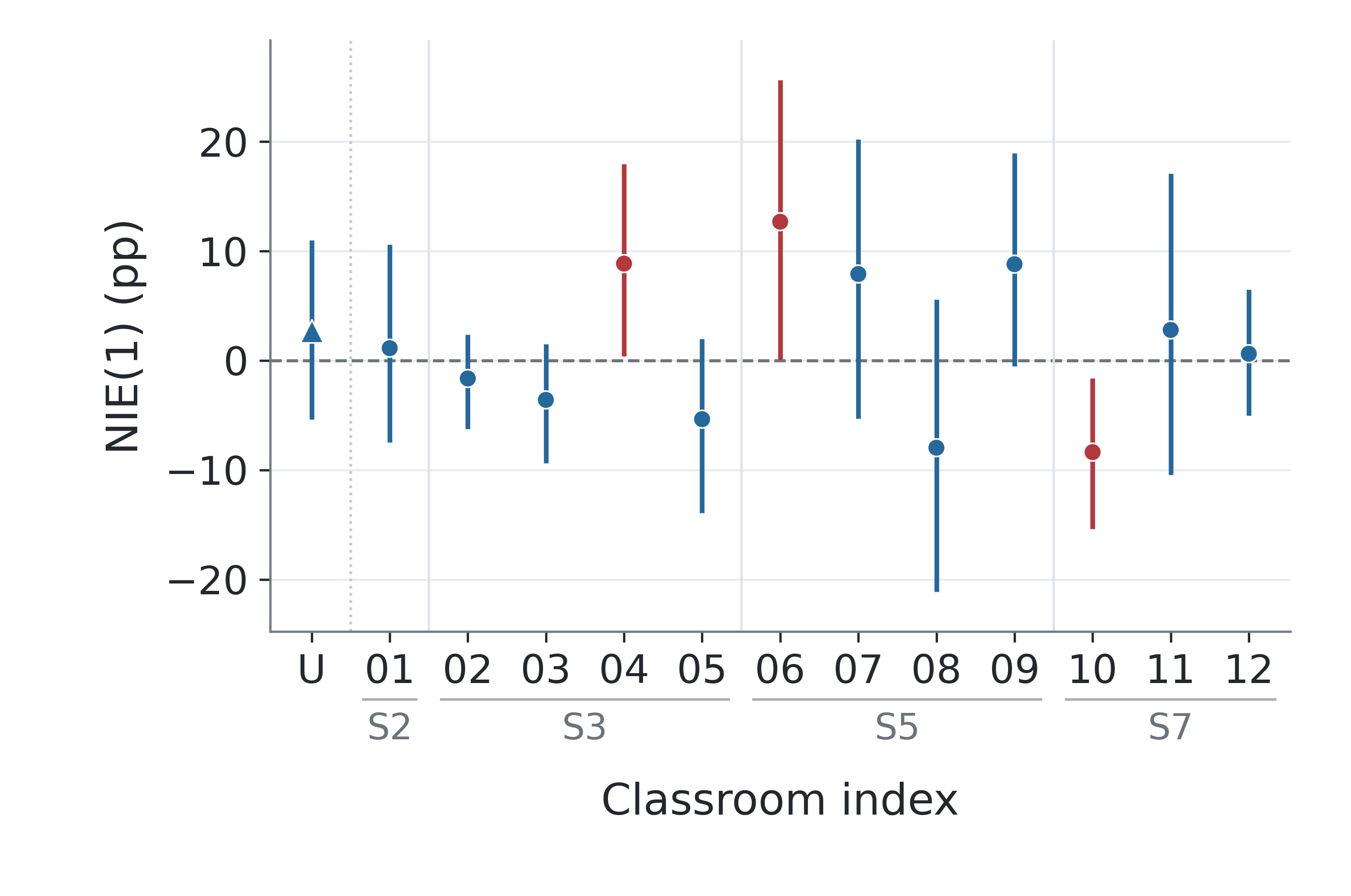}{Natural indirect effect}{fig:recens-components-effects-nie1}
\par\smallskip
\paperpanel{\linewidth}{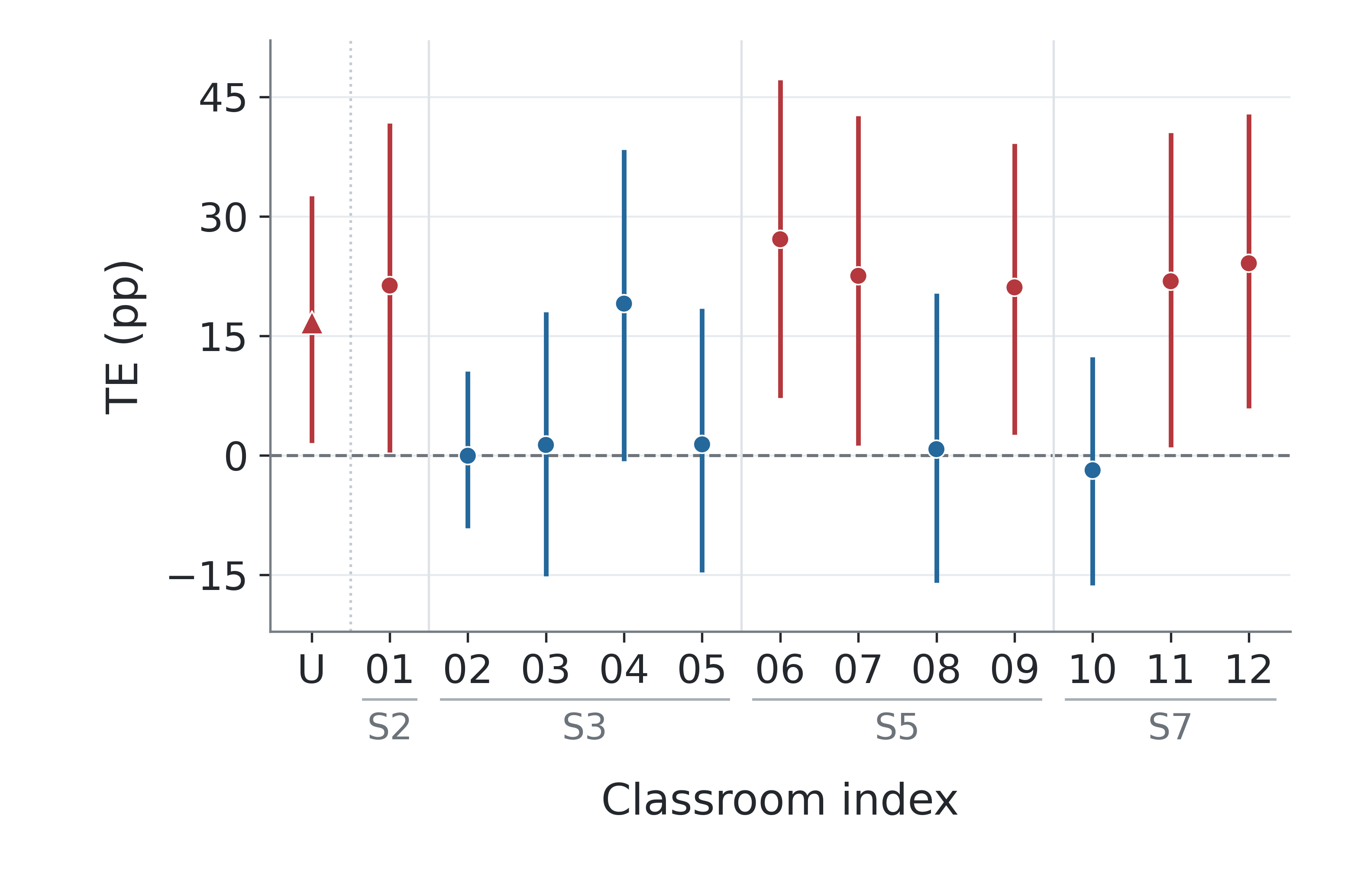}{Total effect}{fig:recens-components-effects-te}
\par\smallskip
\vspace{1.6em}
\includegraphics[width=\linewidth]{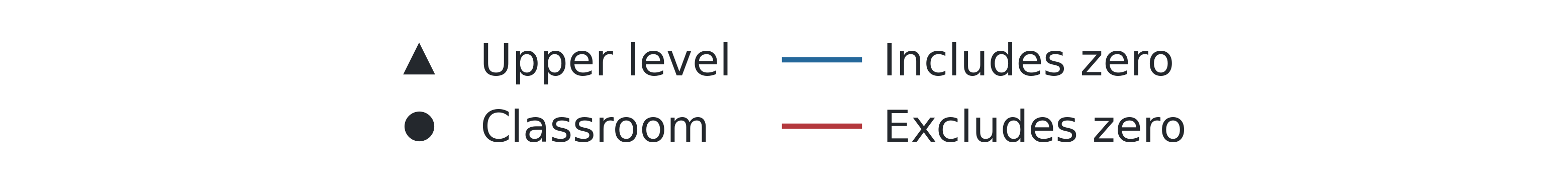}
\end{minipage}
\end{tabular}
\caption{Posterior means and 95\% HPD intervals for the friendship pathways and mediation contrasts. (a) Exposure-related shift in the latent friendship response; (b) mediator--outcome coefficient on the log-odds scale; (c) NDE(0); (d) NIE(1); (e) TE. Natural contrasts are in percentage points (pp). Circles denote classroom estimates and triangles the upper-level estimates (U). Red intervals exclude zero and blue intervals include zero. S2, S3, S5, and S7 identify schools.}
\label{fig:recens-components-effects}
\end{figure}

The posterior mean of the exposure-related shift in the latent friendship response was positive in all 12 classrooms with 10 classroom HPD intervals lying above zero, as shown in Figure~\panelref{fig:recens-components-effects}{fig:recens-components-effects-delta}. The upper-level mean $\mu_\delta$ was 0.8095 (95\% HPD interval $[0.4606,1.1781]$). Conditional on the latent positions and observed covariates, the estimated shifts associated with deskmate exposure were consistently positive across classrooms. A positive shift favors higher-ranked friendship transitions under the assumed ordering, although changes in individual category probabilities also depend on the thresholds and additional-zero probabilities. 

The mediator--outcome coefficient varied more in direction across classrooms and its upper-level value was 0.1572 (95\% HPD interval $[-0.3180,0.6434]$). As shown in Figure~\panelref{fig:recens-components-effects}{fig:recens-components-effects-theta-m}, four classroom HPD intervals lay above zero (Classes~04, 06, 07, and 09) and one lay below zero (Class~10). Thus, although deskmate exposure was associated with a higher latent friendship response across classrooms, a higher response was not consistently associated with a greater probability of joint drinking. The posterior mean of the between-classroom standard deviation $\tau_\delta$ was 0.4255 (95\% HPD interval $[0.0690,0.8053]$), and the corresponding standard deviation for the mediator--outcome coefficient was 0.7017 ($[0.3770,1.0865]$). Because the two coefficients are on different scales, these standard deviations are not directly comparable.

Figure~\panelref{fig:recens-components-effects}{fig:recens-components-effects-nde0}--\subref{fig:recens-components-effects-te} shows the classroom-specific mediation contrasts and Supplementary Table~\ref{supp-tab:supp-primary-fit} lists their posterior means and HPD intervals. The classroom-specific NDE(0) intervals lay above zero in Classes~01 and~12. The NIE(1) was positive with an interval above zero in Class~04 (8.8540 percentage points, 95\% HPD interval $[0.3948,17.9340]$) and Class~06 (12.6823, $[0.0727,25.6085]$). It was negative with an interval below zero in Class~10 ($-8.3696$, $[-15.4064,-1.6314]$), whereas the indirect intervals for the remaining nine classrooms included zero. The upper-level result describes the overall contrast without imposing a common direction on every classroom pathway.

The posterior means of NIE(1) and the mediator--outcome coefficient had the same sign in all 12 classrooms (Figure~\panelref{fig:recens-components-effects}{fig:recens-components-effects-theta-m} and \panelref{fig:recens-components-effects}{fig:recens-components-effects-nie1}). Classes~04, 06, and~10 had similar posterior mean exposure shifts but differed in their mediator--outcome coefficients. The corresponding indirect contrasts were positive in Classes~04 and~06 and negative in Class~10. In Class~10, the negative indirect contrast offset the positive direct contrast in terms of posterior means, yielding a total contrast close to zero. These classroom-specific estimates reveal differences in the estimated mediation pathways that are not conveyed by the upper-level contrast alone.
Averaging the classroom-specific posterior means in Supplementary Table~\ref{supp-tab:supp-primary-fit} with equal weights gives overall means of approximately 0.8114 for the exposure-related shift, 0.1571 for the mediator--outcome coefficient, and 11.9118, 1.3206, and 13.2323 percentage points for NDE(0), NIE(1), and TE, respectively.

\begin{table}[htb!]
\centering
\begin{tabular}{lrr}
\toprule
Quantity & Posterior mean & 95\% HPD interval \\
\midrule
$\Psi_{\mathrm U}(0,0)$ & 31.08 & $[19.80,43.08]$ \\
$\Psi_{\mathrm U}(1,0)$ & 45.07 & $[27.10,63.29]$ \\
$\Psi_{\mathrm U}(0,1)$ & 33.57 & $[20.84,47.91]$ \\
$\Psi_{\mathrm U}(1,1)$ & 47.77 & $[28.61,67.36]$ \\
\midrule
$\mathrm{NDE}_{\mathrm U}(0)$ & 13.9962 & $[0.5325,27.6888]$ \\
$\mathrm{NIE}_{\mathrm U}(1)$ & 2.6908 & $[-5.3846,10.9737]$ \\
$\mathrm{TE}_{\mathrm U}$ & 16.6870 & $[1.6032,32.5371]$ \\
\bottomrule
\end{tabular}
\caption{Standardized upper-level risks (percent) and natural contrasts (percentage points) for joint drinking. The estimates use the upper-level coefficients and are standardized over all 1,125 outcome dyads.}
\label{tab:recens-risks-effects}
\end{table}

Table~\ref{tab:recens-risks-effects} gives the standardized upper-level risks and their differences. The posterior mean risk was 31.08\% under $(a,a')=(0,0)$ and increased to 45.07\% when outcome exposure changed to one while the mediator regime remained at zero. Changing the mediator regime to one further increased the estimated risk to 47.77\%. The NIE(1) was 2.6908 percentage points and its 95\% HPD interval included both negative and positive values ($[-5.3846,10.9737]$). The NDE(0) and TE were larger, at 13.9962 and 16.6870 percentage points, respectively. Their 95\% HPD intervals lay above zero, with 95\% HPD interval as $[0.5325,27.6888]$ and $[1.6032,32.5371]$. On the risk-difference scale, the fitted decomposition attributed a greater share of the overall contrast to the direct component, and the direction and size of the indirect component remained uncertain.

\subsection{Model Diagnostics}
\label{sec:empirical-diagnostics}

\begin{figure}[htb!]
\centering
\setlength{\tabcolsep}{0pt}
\begin{tabular}{@{}cc@{}}
\paperpanel{.5\linewidth}{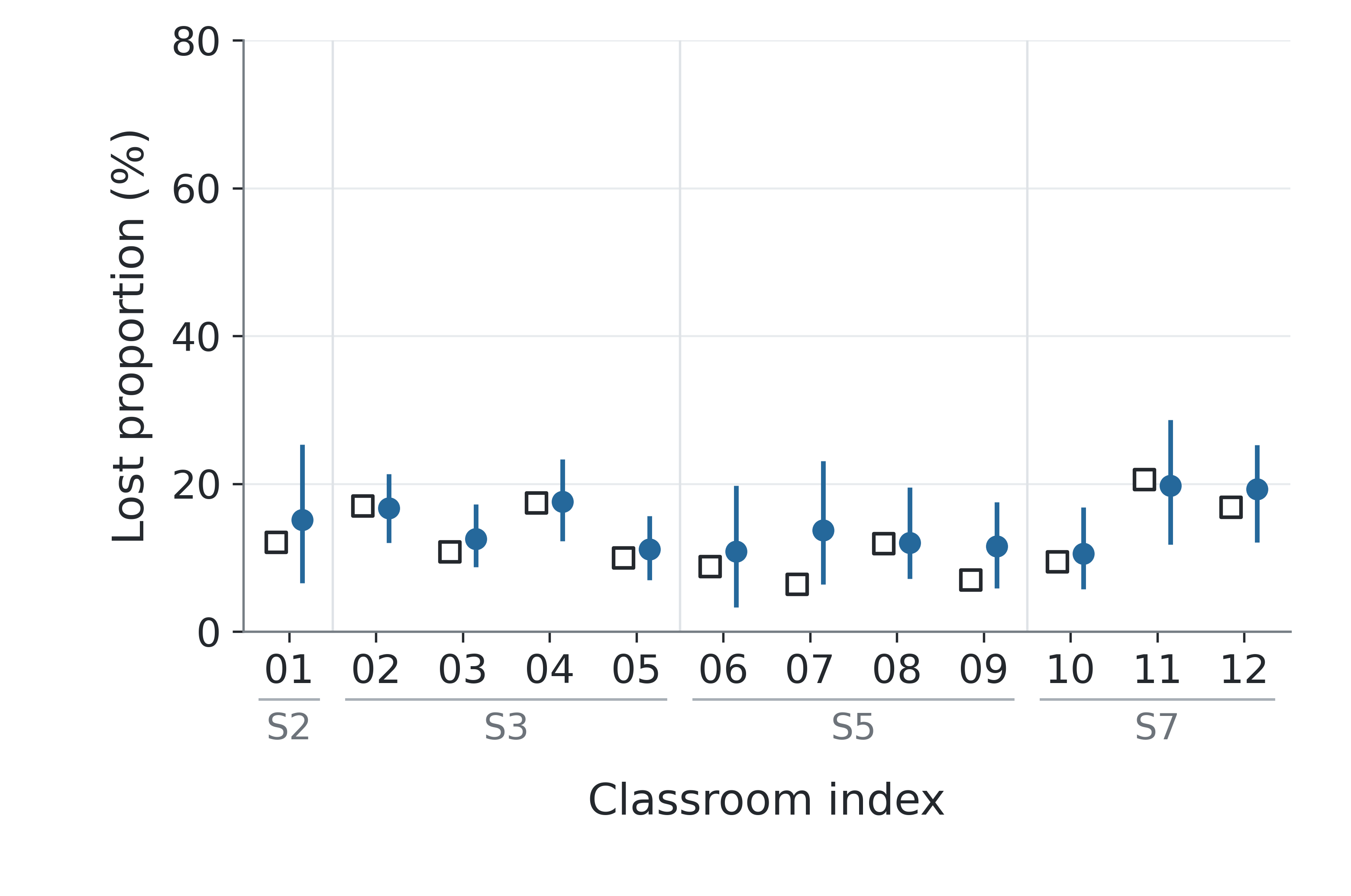}{Lost}{fig:category-ppc-lost}
&
\paperpanel{.5\linewidth}{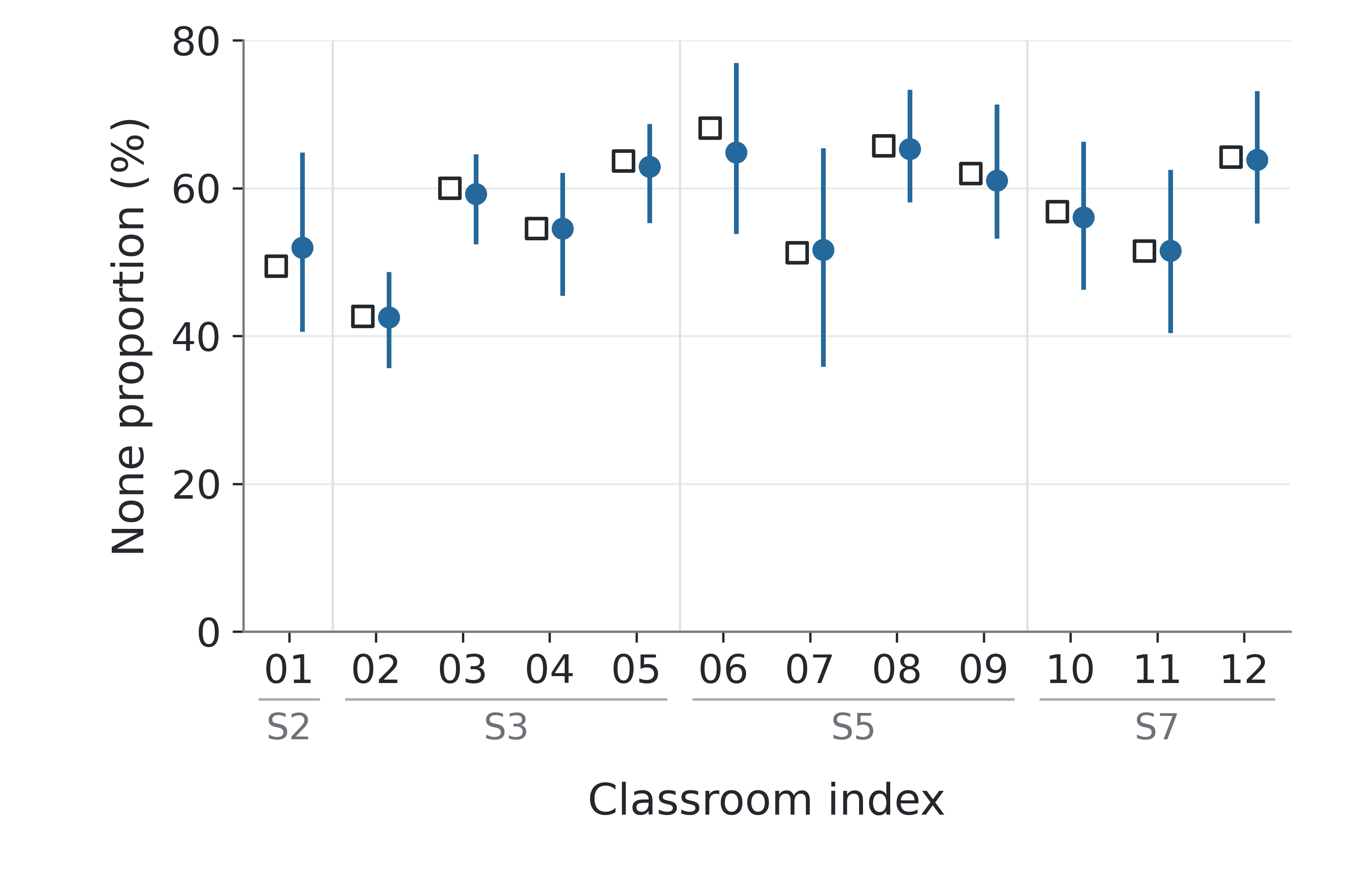}{None}{fig:category-ppc-none} \\[3pt]
\paperpanel{.5\linewidth}{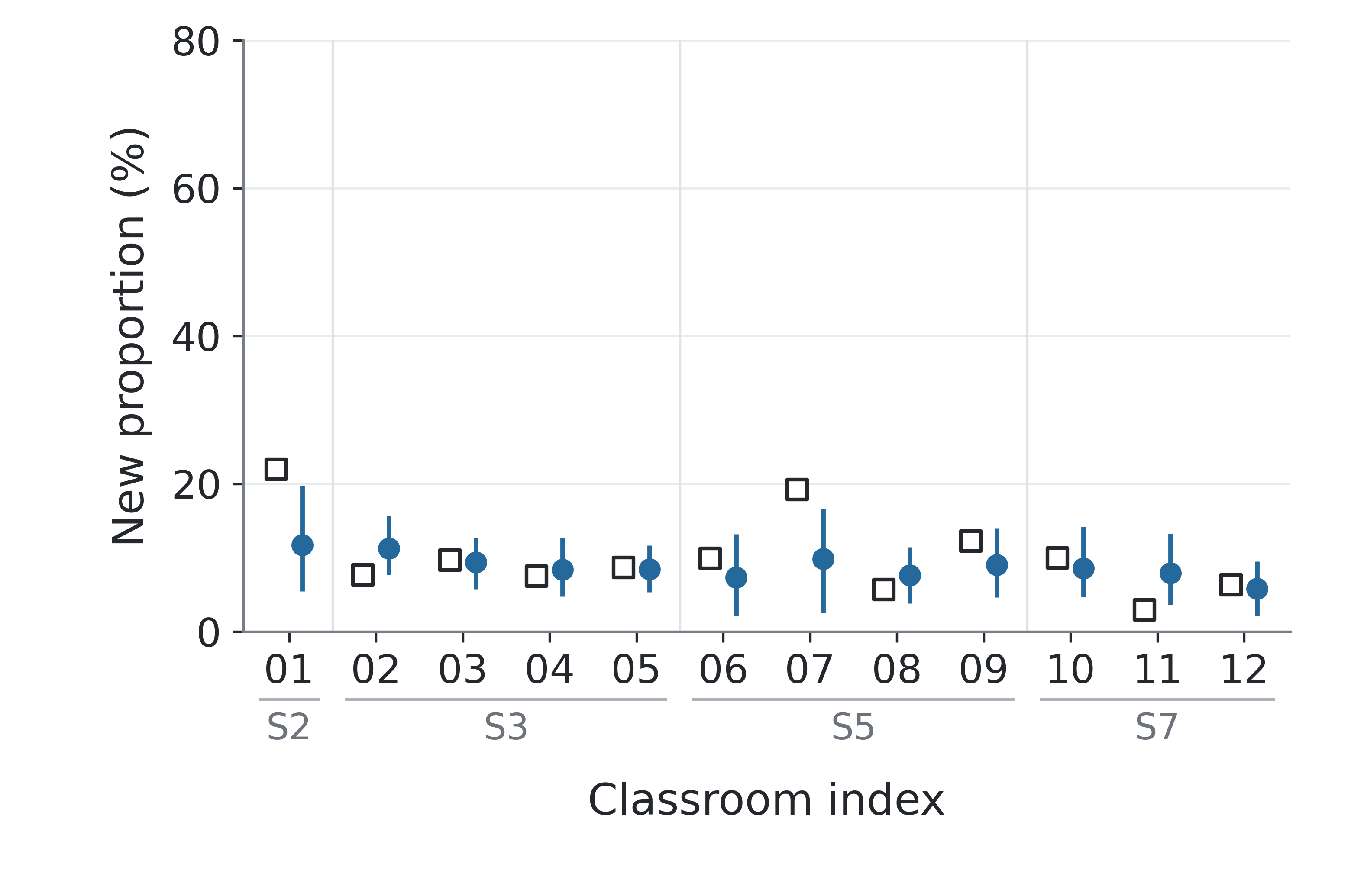}{New}{fig:category-ppc-new}
&
\paperpanel{.5\linewidth}{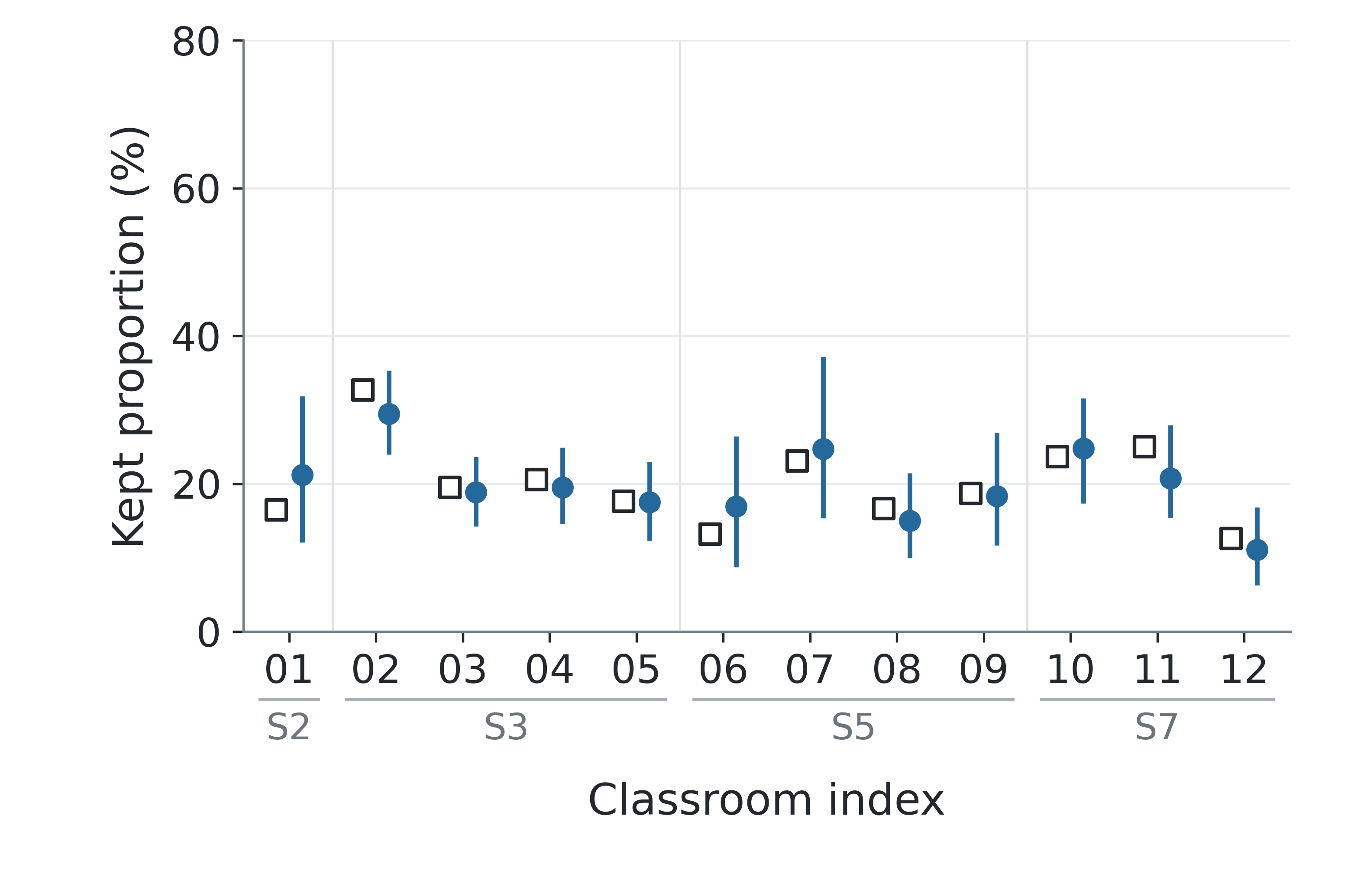}{Kept}{fig:category-ppc-kept}
\end{tabular}
\par\smallskip
\includegraphics[width=.65\linewidth]{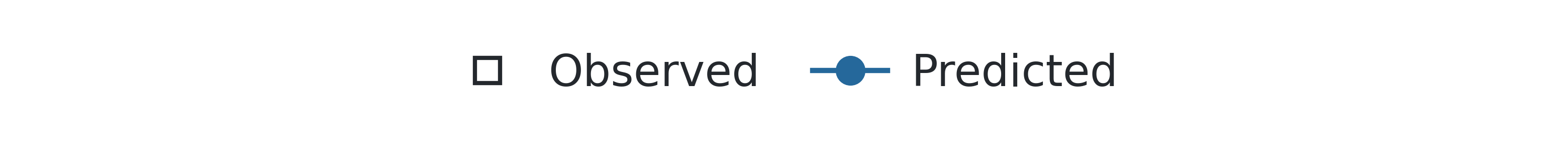}
\caption{Posterior predictive checks of classroom-specific friendship-transition proportions: (a) Lost, (b) None, (c) New, and (d) Kept. Open squares show observed proportions; blue points and bars show predictive means and central 95\% predictive intervals from 200 replicated networks per classroom. The denominator is the full set of network dyads in each classroom. S2, S3, S5, and S7 identify schools.}
\label{fig:category-ppc}
\end{figure}

To assess the fit of the friendship measurement component, we generated 200 replicate networks per classroom from the fitted model and compared the proportions of the four transition categories with their observed counterparts \citep{gelman1996posterior}. As shown in Figure~\ref{fig:category-ppc}, the observed proportions fell within the corresponding 95\% predictive intervals in 45 of the 48 classroom-by-category comparisons. The proportion of persistent non-friendship varied across classrooms and the predictive mean for None differed from its observed proportion by at most 3.2692 percentage points. All three comparisons outside their intervals concerned new friendships (Figure~\panelref{fig:category-ppc}{fig:category-ppc-new}). The model underpredicted this proportion in Classes~01 and~07 and overpredicted it in Class~11. The observed proportions of Lost, None, and Kept fell within the predictive intervals in all classrooms.

Allowing the additional-zero intercepts to vary across classrooms improved the reproduction of persistent non-friendship. Across classrooms, the mean absolute difference between the observed and predictive mean proportions of None was 0.8701 percentage points. As shown in Supplementary Figure~\ref{supp-fig:supp-zero-intercept-ppc}, the corresponding difference was 6.0743 percentage points when the model was fitted with a common additional-zero intercept. Under the model with classroom-specific intercepts, the posterior means of the classroom-average additional-zero probabilities ranged from 31.42\% to 58.08\%. Among dyads with an observed None transition, the posterior mean proportion allocated to the additional-zero component ranged from 71.14\% to 89.92\% across classrooms.

We assessed the outcome component in a similar way. For each posterior draw, we replicated the friendship transitions together with the joint-drinking outcomes of the 1,125 outcome dyads and evaluated the outcome model at the replicated latent response. As shown in Supplementary Figure~\ref{supp-fig:supp-outcome-ppc}(a)--(c), the observed joint-drinking proportions fell within the central 95\% predictive intervals across the 10,000 replicates for all 12 classrooms, both exposure groups, and all four friendship transition categories.

\subsection{Sensitivity to Mediator--Outcome Disturbance Correlation}
\label{sec:rho-sensitivity}

Following the sensitivity principle of \citet{imai2010identification}, we assess departures from mediator--outcome independence through correlated structural disturbances. We adapt this principle to the logistic outcome model. Let $\rho\in(-1,1)$ denote the correlation between the Gaussian mediator residual and the latent outcome disturbance. A shared normal component and an independent logistic component define a working family indexed by $\rho$. Integrating over the independent logistic component gives the adjusted logit conditional on the mediator residual:
\begin{equation*}
\eta_{\rho,k}\{a, M_{k,ij}(a')\} = \eta_{0,k}\{a, M_{k,ij}(a')\} + \frac{\rho \pi \sqrt{\phi}\, \delta_k(a-a')}{\sqrt{3(1 - \rho^2)}},
\end{equation*}
where $\eta_{0,k}$ is the baseline outcome predictor, the logit of $q_{k,ij}$ in Equation~\eqref{eq:outcome}. The symbol $\pi$ in the adjustment denotes the mathematical constant. Supplementary Section~\ref{supp-app:rho-derivation} gives the derivation. The adjustment vanishes when $a = a'$, which preserves the same-regime risks and TE by construction. Only the mixed-regime risks vary with $\rho$. The decomposition of TE into direct and indirect contrasts therefore depends on $\rho$.

We recomputed the upper-level natural contrasts from the baseline posterior draws without refitting the model. The risks in Equation~\eqref{eq:upper-risks} were evaluated at $\rho=-0.9,-0.8,\ldots,0.9$ with the same value of $\rho$ in every classroom. For these contrasts, $\mu_\delta$ replaces $\delta_k$ in the adjustment, which gives
\begin{equation*}
\eta^{\mathrm U}_{\rho,k} \{a,M^{\mathrm U}_{k,ij}(a')\} = \eta^{\mathrm U}_{0,k}\{a,M^{\mathrm U}_{k,ij}(a')\} + \frac{\rho\pi\sqrt{\phi}\, \mu_\delta(a-a')}{\sqrt{3(1-\rho^2)}},
\end{equation*}
where $\eta^{\mathrm U}_{0,k}$ is the outcome predictor evaluated at $\boldsymbol{\theta}$, the logit of $q^{\mathrm U}_{k,ij}$. As in the main analysis, each dyad retains its mediator distribution under $a'=0$. Within each posterior draw, we integrated the adjusted predicted probabilities over the mediator residual as in Section~\ref{sec:estimation} and standardized the resulting risks over all outcome dyads.

\begin{figure}[htb!]
\centering
\setlength{\tabcolsep}{0pt}
\begin{tabular}{@{}cc@{}}
\paperpanel{.5\linewidth}{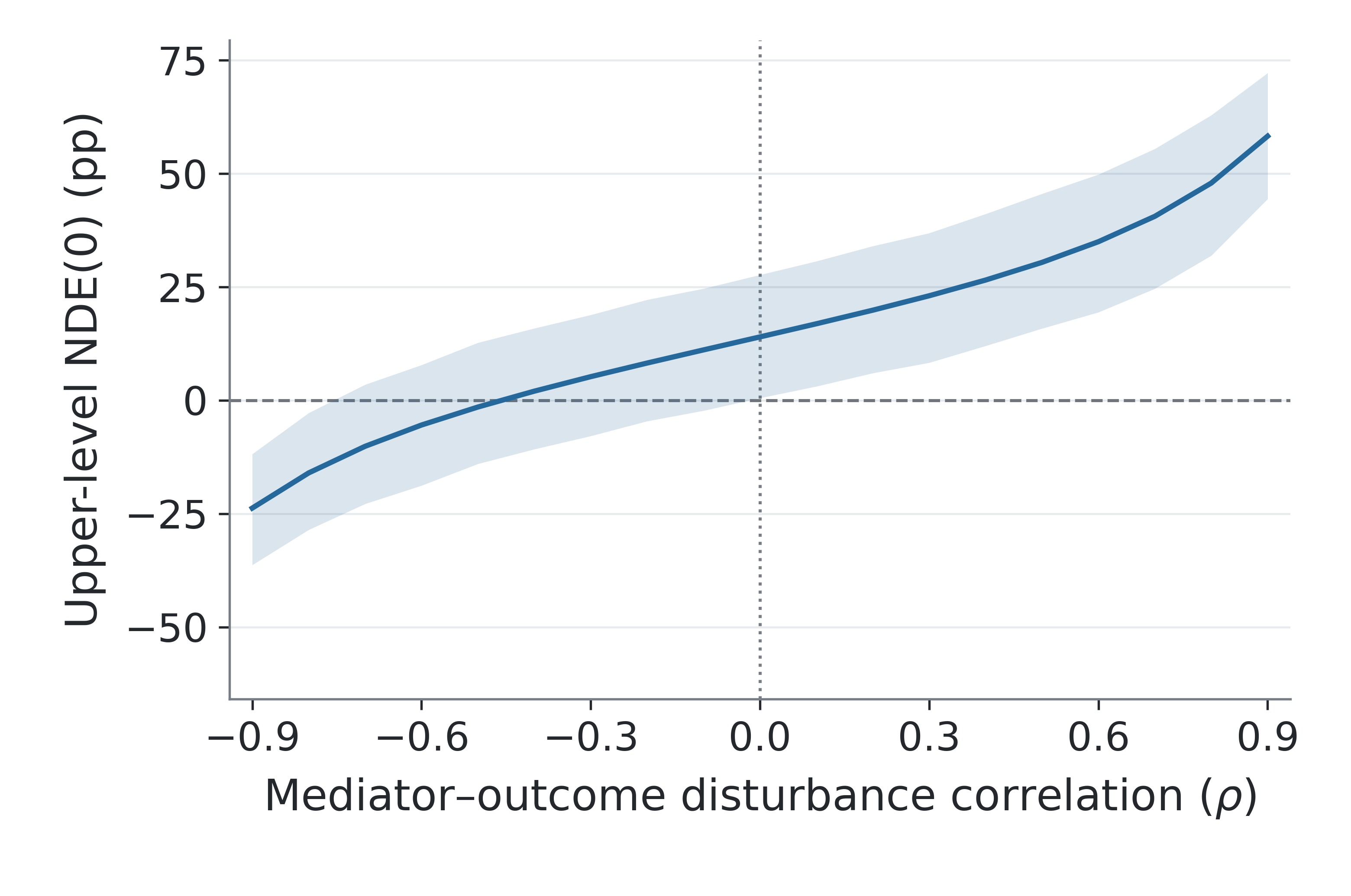}{Natural direct effect}{fig:recens-sensitivity-nde0}
&
\paperpanel{.5\linewidth}{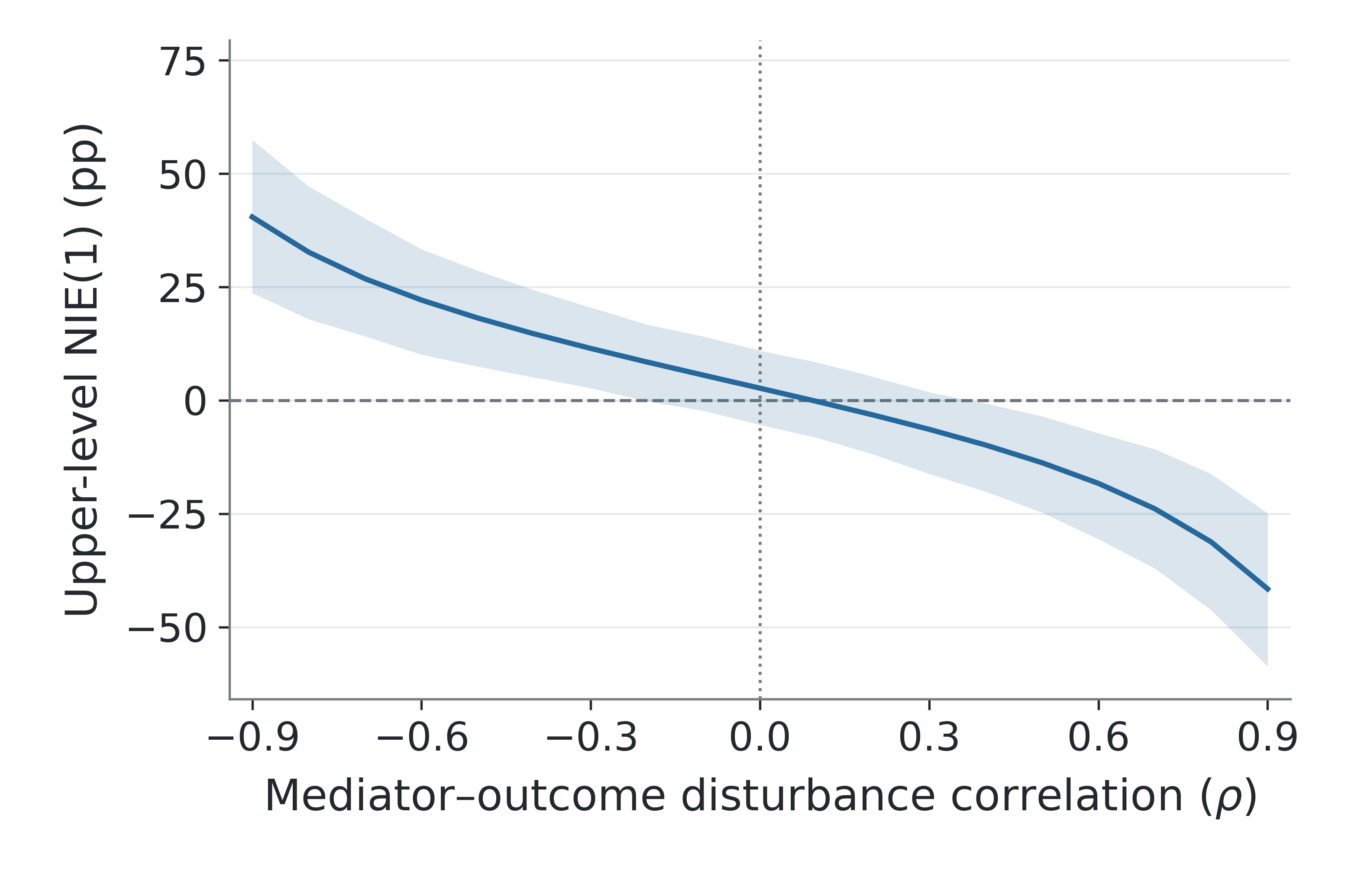}{Natural indirect effect}{fig:recens-sensitivity-nie1} \\[3pt]
\multicolumn{2}{c}{\paperpanel{.5\linewidth}{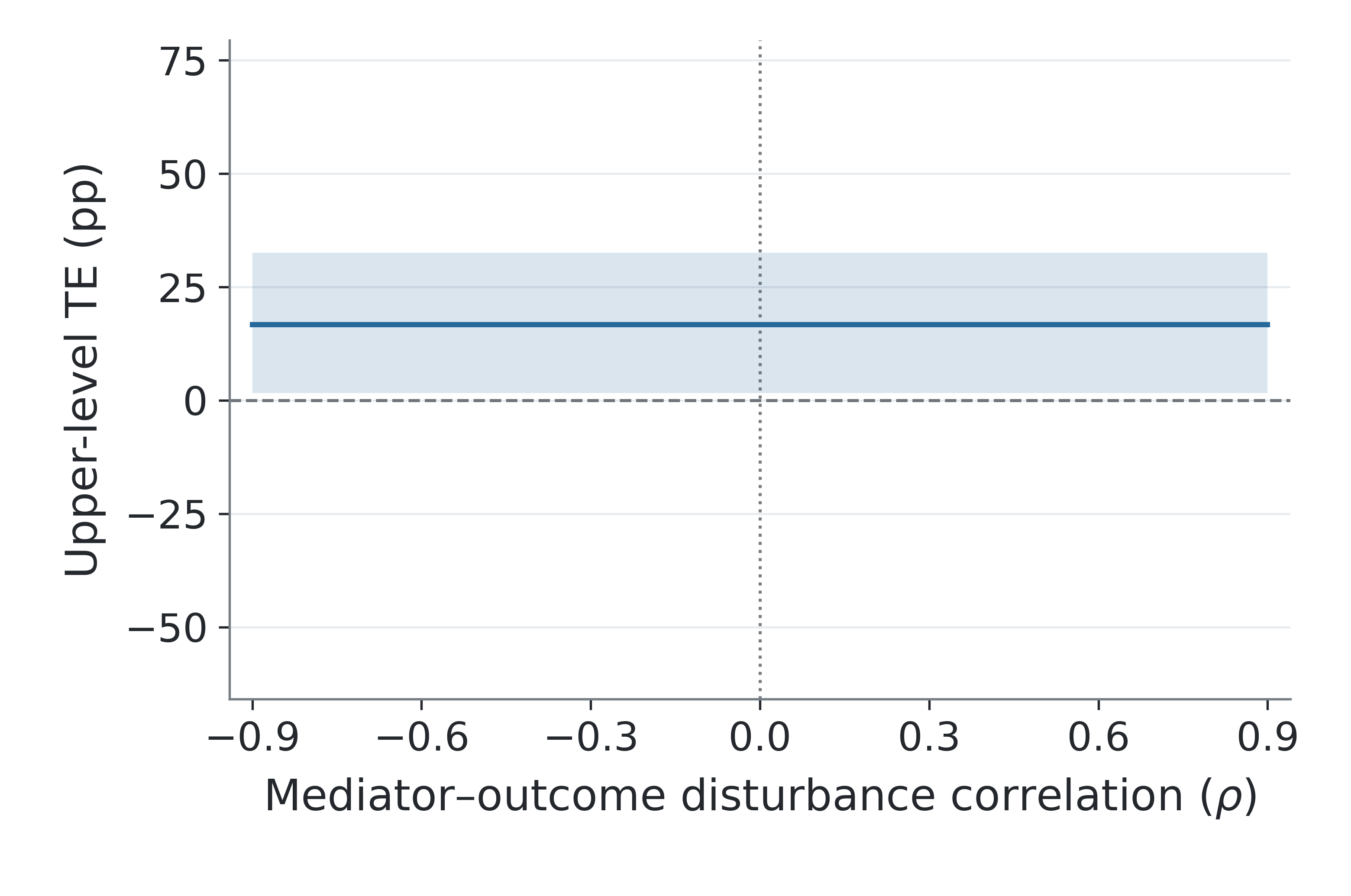}{Total effect}{fig:recens-sensitivity-te}}
\end{tabular}
\caption{Sensitivity of the upper-level RECENS contrasts to the mediator--outcome disturbance correlation ($\rho$). (a) NDE(0); (b) NIE(1); (c) TE. All contrasts are in percentage points. Lines give posterior means and shaded regions give pointwise 95\% HPD intervals. The working family holds TE fixed.}
\label{fig:recens-sensitivity}
\end{figure}

Figure~\ref{fig:recens-sensitivity} shows how the upper-level contrasts vary with $\rho$. At $\rho=0$, the posterior mean of NIE(1) (Figure~\panelref{fig:recens-sensitivity}{fig:recens-sensitivity-nie1}) was 2.6908 percentage points (95\% HPD interval $[-5.3846,10.9737]$), as in Table~\ref{tab:recens-risks-effects}. It decreased to $-0.2052$ percentage points ($[-8.1952,8.4314]$) at $\rho=0.1$. Linear interpolation between these two values placed the sign change of the posterior mean at $\rho\approx0.0929$. On the evaluated grid, the HPD interval for NIE(1) lay above zero for $\rho\leq-0.3$ and below zero for $\rho\geq0.4$. As $\rho$ increased, the posterior mean of the direct contrast increased and that of the indirect contrast decreased. The total contrast (Figure~\panelref{fig:recens-sensitivity}{fig:recens-sensitivity-te}) remained fixed at 16.6870 percentage points (95\% HPD interval $[1.6032,32.5371]$) by construction. The decomposition of the total contrast is therefore sensitive to the assumed mediator--outcome disturbance correlation. Supplementary Figure~\ref{supp-fig:supp-equal-class-sensitivity}(a)--(c) gives the corresponding results for the equal-class contrasts, which average the classroom-specific contrasts with equal weights within each posterior draw.

\section{Simulation Study}
\label{sec:simulation}

\subsection{Design}

The simulation assesses the recovery of classroom-specific direct and indirect contrasts under different ordinal measurement conditions and levels of zero inflation. Each dataset contains 20 classrooms whose sizes are sampled independently from 20, 25, and 30 students with equal probabilities. We use two-dimensional latent positions and generate exposure independently for each dyad with probability 0.15. The continuous mediator is generated from the latent network regression in Equation~\eqref{eq:latent-response} and the binary outcome follows the logistic model in Equation~\eqref{eq:outcome}. Unlike the empirical analysis, the simulation generates outcomes for all network dyads so that $\mathcal{R}_k=\mathcal{E}_k$. To focus on the overall level of zero inflation, we use a common additional-zero intercept with $b_{\pi,k}=0$ in both the generating and fitted models. The mixing probabilities vary across dyads through covariate effects shared by all classrooms. Supplementary Section~\ref{supp-app:simulation-generation} gives the generating parameter distributions and the covariate generation procedure.

\begin{table}[htb!]
\centering
\begin{tabular}{ll}
\toprule
Factor & Setting \\
\midrule
Number of classrooms & 20 \\
Classroom size & 20, 25, or 30 \\
Latent dimension & 2 \\
Exposure probability & 0.15 \\
\midrule
Ordinary-component profiles & \\
\quad Balanced & Standard-normal quartile thresholds \\
\quad Lost-concentrated & $(55,20,15,10)\%$ \\
\quad None-concentrated & $(15,55,20,10)\%$ \\
\quad New-concentrated & $(10,15,55,20)\%$ \\
\quad Kept-concentrated & $(10,15,20,55)\%$ \\
\midrule
Mean additional-zero targets & 5\%, 15\%, 30\%, 50\%, 70\%, 90\% \\
Replications & 100 per condition \\
\bottomrule
\end{tabular}
\caption{Simulation conditions. The balanced profile uses the thresholds of the fitted model. For the concentrated profiles, the four target proportions represent Lost, None, New, and Kept, before any replacements by the additional-zero process.}
\label{tab:simulation-design}
\end{table}

As shown in Table~\ref{tab:simulation-design}, we cross five ordinary-component category profiles with six target mean additional-zero probabilities, which yields 30 conditions. Each of the four concentrated profiles assigns more probability to one of the categories Lost, None, New, and Kept. Their generating thresholds are empirical quantiles of the realized latent responses pooled across all classrooms within each dataset, taken at the cumulative probabilities that correspond to the target category proportions. The balanced profile uses the same standard-normal quartile thresholds as the fitted model. For each dataset and target level, we calibrate the common additional-zero intercept so that the mean mixing probability across all network dyads equals the target.

Within each replication, all 30 conditions share the same generating parameters for the mediator and outcome models, latent positions, exposure, covariates, continuous mediators, and outcomes. The generating mediation contrasts are held fixed across the measurement conditions of a replication. Only the measurement of the mediator changes, through the generating thresholds and the additional-zero process. The fitted model uses fixed standard-normal quartile thresholds in all conditions. Under the concentrated profiles, the generating and fitted models can therefore differ in both category frequencies and relative threshold spacing. These conditions assess effect recovery under the combined influence of the two differences. The balanced profile is the reference condition in which the generating and fitted thresholds coincide.

\subsection{Estimation and Evaluation}

For each simulated classroom, we computed reference risks from Equation~\eqref{eq:risks} with the generating parameters, latent positions, and covariates. We approximated the expectation over the normal mediator residual with the normal quantiles at the midpoints of 200 equally spaced probability bins. The reference natural contrasts are the differences between these risks.

Each fitted model used fixed standard-normal quartile thresholds and an estimated precision parameter. We ran a single MCMC chain of 100,000 iterations for each fitted model. After discarding the first 50,000 iterations, we retained every 20th draw, which gave 2,500 posterior draws. We obtained the fitted contrasts by posterior g-computation as described in Section~\ref{sec:estimation}.

We evaluated estimation accuracy with the bias and root mean squared error (RMSE) of the posterior means and interval performance with the mean width and empirical coverage of the 95\% HPD intervals \citep{morris2019using}. For each condition, the performance measures were aggregated over 2,000 classroom-specific estimates from 100 independently generated datasets. Each estimate was evaluated against its own generating contrast.

Because classrooms within the same dataset share estimated upper-level parameters, we quantified the uncertainty in empirical coverage with a dataset-level cluster bootstrap \citep{field2007bootstrapping}. We resampled complete datasets with replacement 2,000 times and used the 2.5th and 97.5th percentiles of the bootstrap coverage estimates as the limits of 95\% confidence intervals.

\subsection{Results}

\begin{figure}[htb!]
\centering
\setlength{\tabcolsep}{0pt}
\begin{tabular}{@{}cc@{}}
\paperpanel{.5\linewidth}{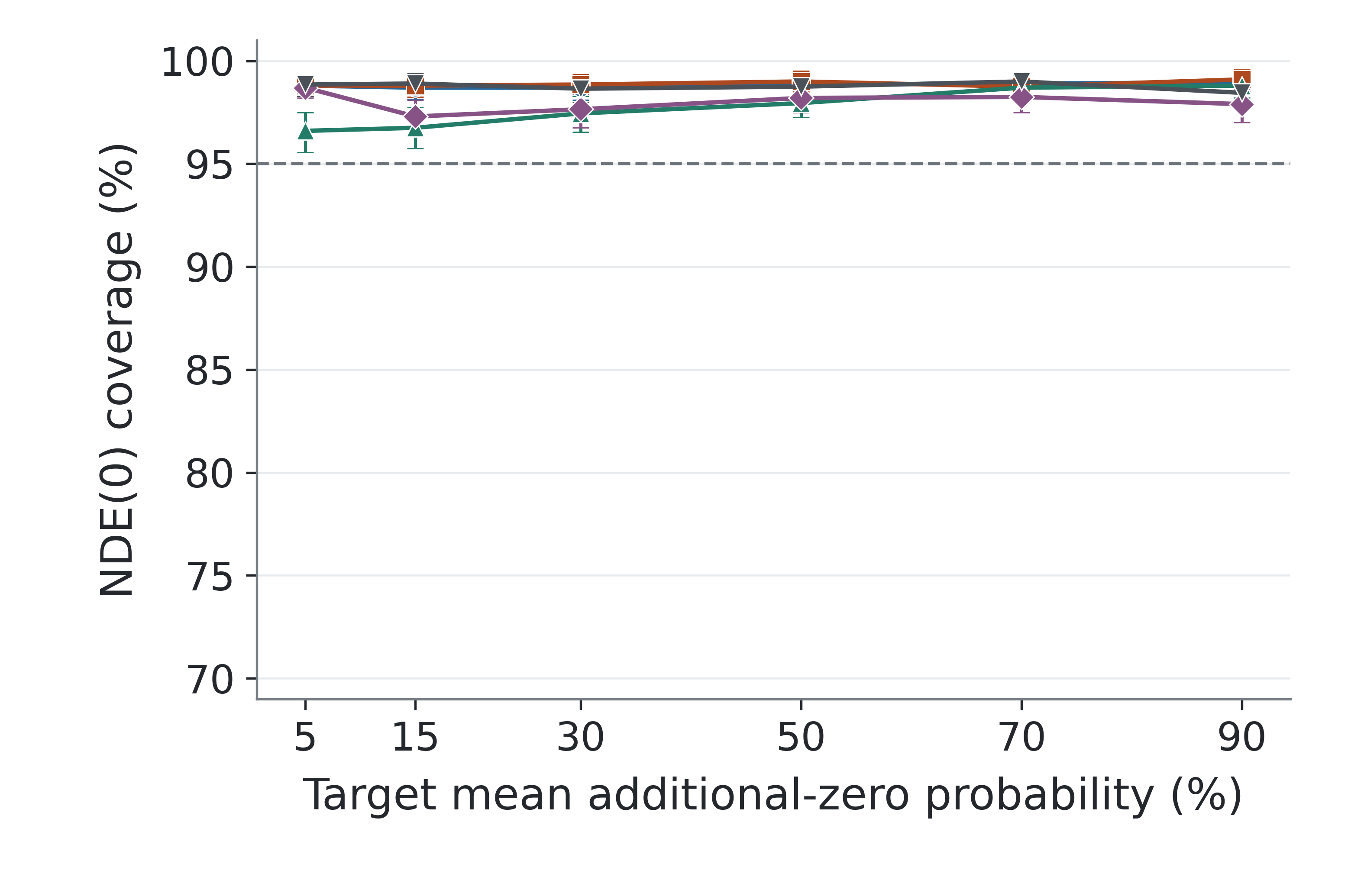}{NDE(0) coverage}{fig:simulation-coverage-nde0}
&
\paperpanel{.5\linewidth}{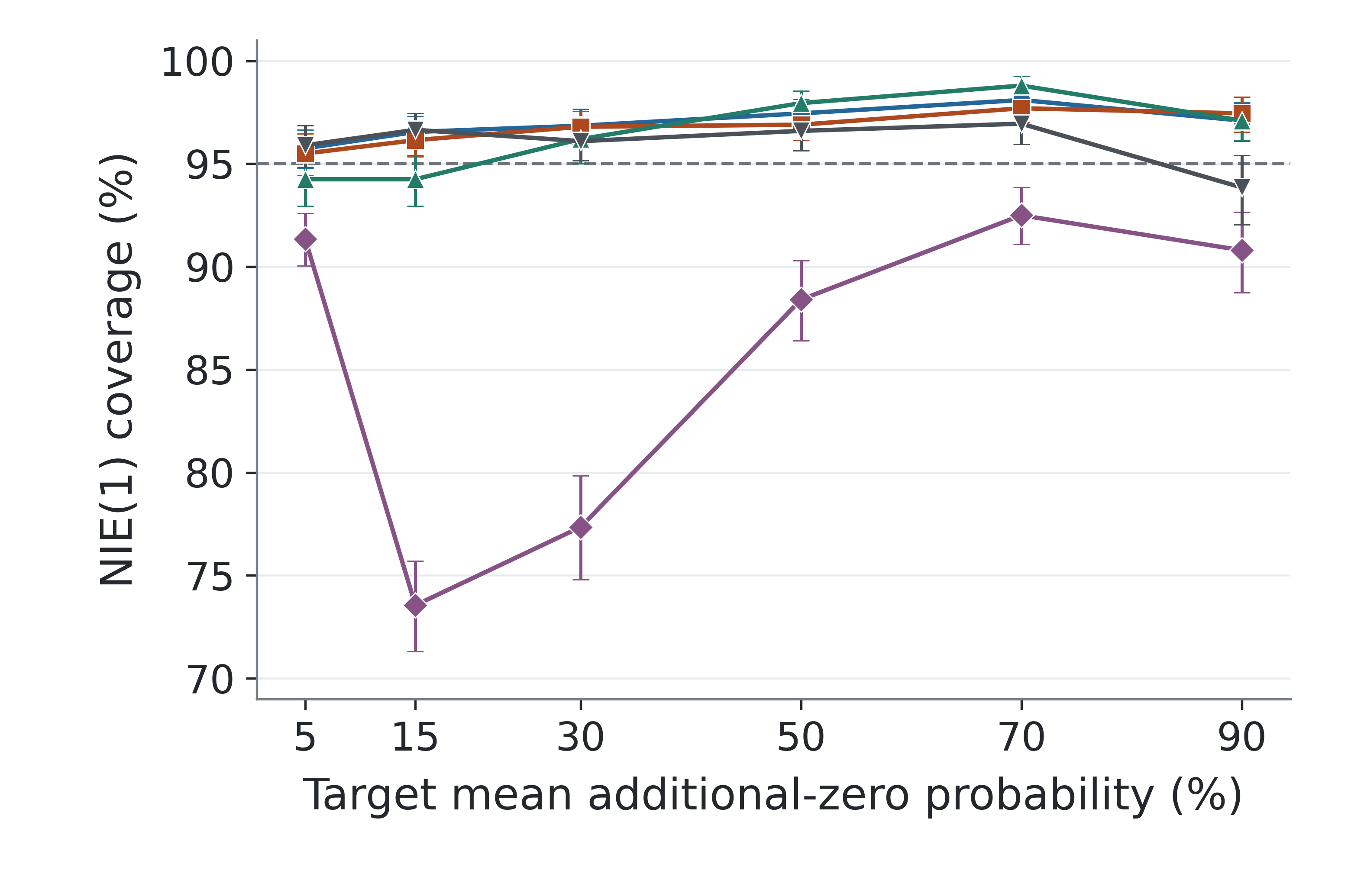}{NIE(1) coverage}{fig:simulation-coverage-nie1}
\end{tabular}
\par\smallskip
\includegraphics[width=.94\linewidth]{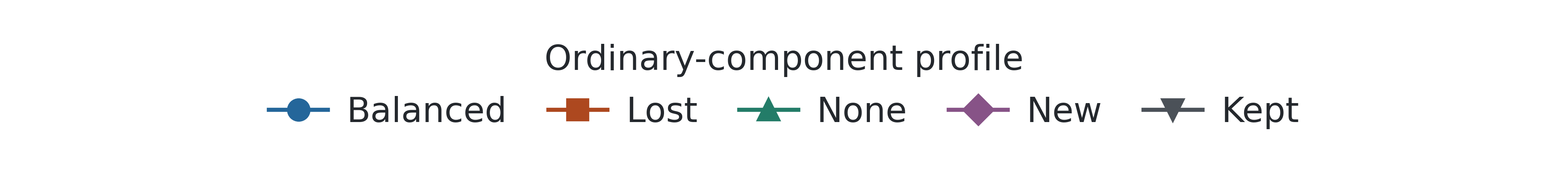}
\caption{Empirical coverage of 95\% HPD intervals for classroom-specific (a) NDE(0) and (b) NIE(1). Bars give 95\% bootstrap confidence intervals based on resampling complete datasets. The dashed horizontal line marks nominal coverage (95\%). The legend identifies the balanced, Lost-concentrated, None-concentrated, New-concentrated, and Kept-concentrated profiles of the ordinary ordinal component before additional-zero replacement.}
\label{fig:simulation-coverage}
\end{figure}

Figure~\ref{fig:simulation-coverage} shows the empirical coverage of the 95\% HPD intervals for NDE(0) and NIE(1). Coverage of NDE(0) (Figure~\panelref{fig:simulation-coverage}{fig:simulation-coverage-nde0}) ranged from 96.60\% to 99.10\% and exceeded the nominal level in all conditions. Across conditions, the mean HPD interval width for NDE(0) was 19.7701 to 23.3436 percentage points, which is large relative to its RMSE of 3.9944 to 4.9319 percentage points and is consistent with this conservative coverage. For NIE(1) (Figure~\panelref{fig:simulation-coverage}{fig:simulation-coverage-nie1}), coverage ranged from 93.85\% to 98.80\% across the balanced, Lost-, None-, and Kept-concentrated profiles. The New-concentrated profile showed undercoverage at all additional-zero targets, with coverage as low as 73.55\% and 77.35\% at the 15\% and 30\% targets, respectively. Interval coverage of the indirect contrast was more sensitive to the ordinal measurement conditions than that of the direct contrast. Supplementary Tables~\ref{supp-tab:supp-sim-nde} and~\ref{supp-tab:supp-coverage} give the full results for NDE(0) and NIE(1).

\begin{figure}[htb!]
\centering
\setlength{\tabcolsep}{0pt}
\begin{tabular}{@{}cc@{}}
\paperpanel{.5\linewidth}{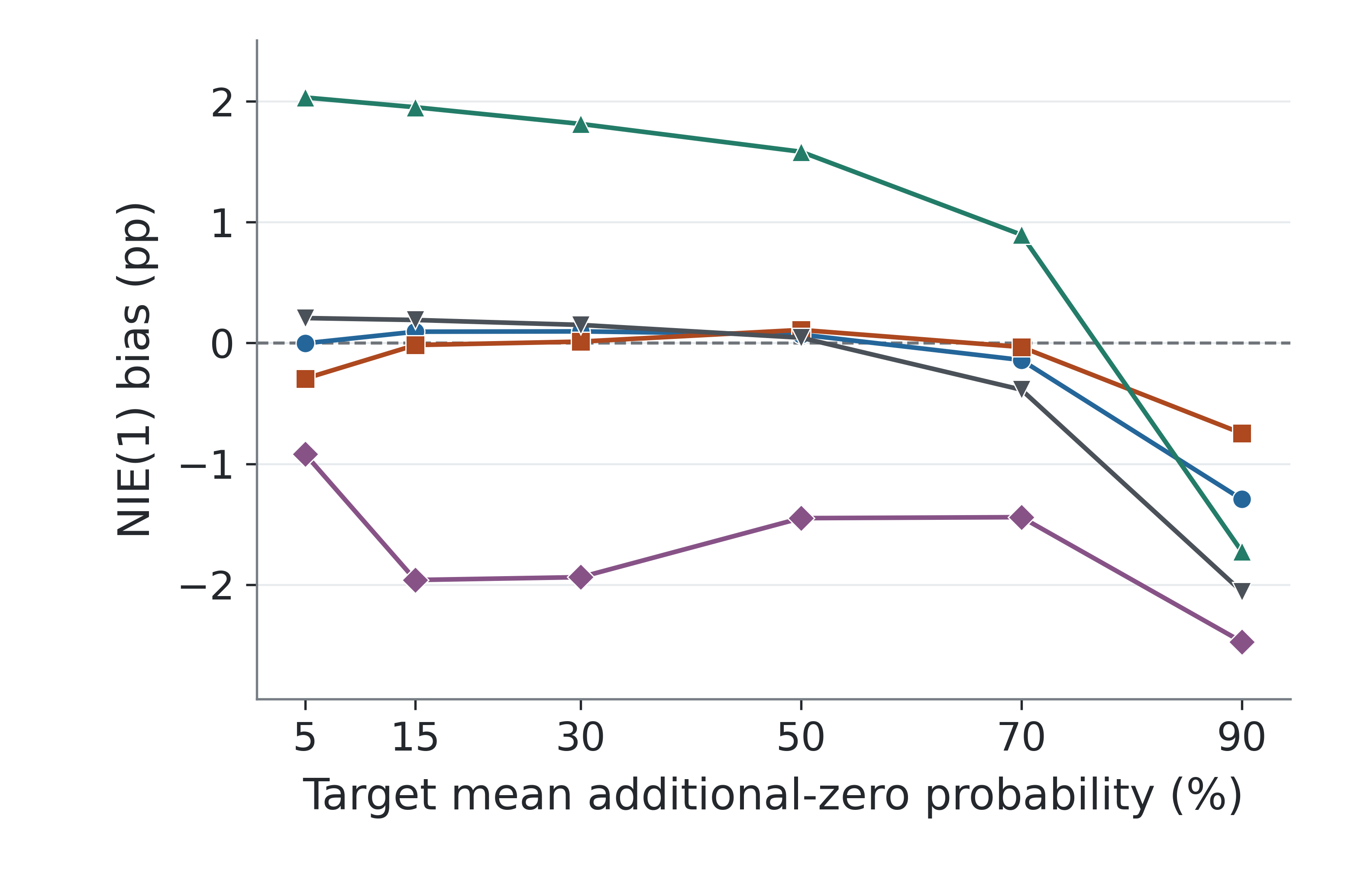}{Bias}{fig:simulation-accuracy-bias}
&
\paperpanel{.5\linewidth}{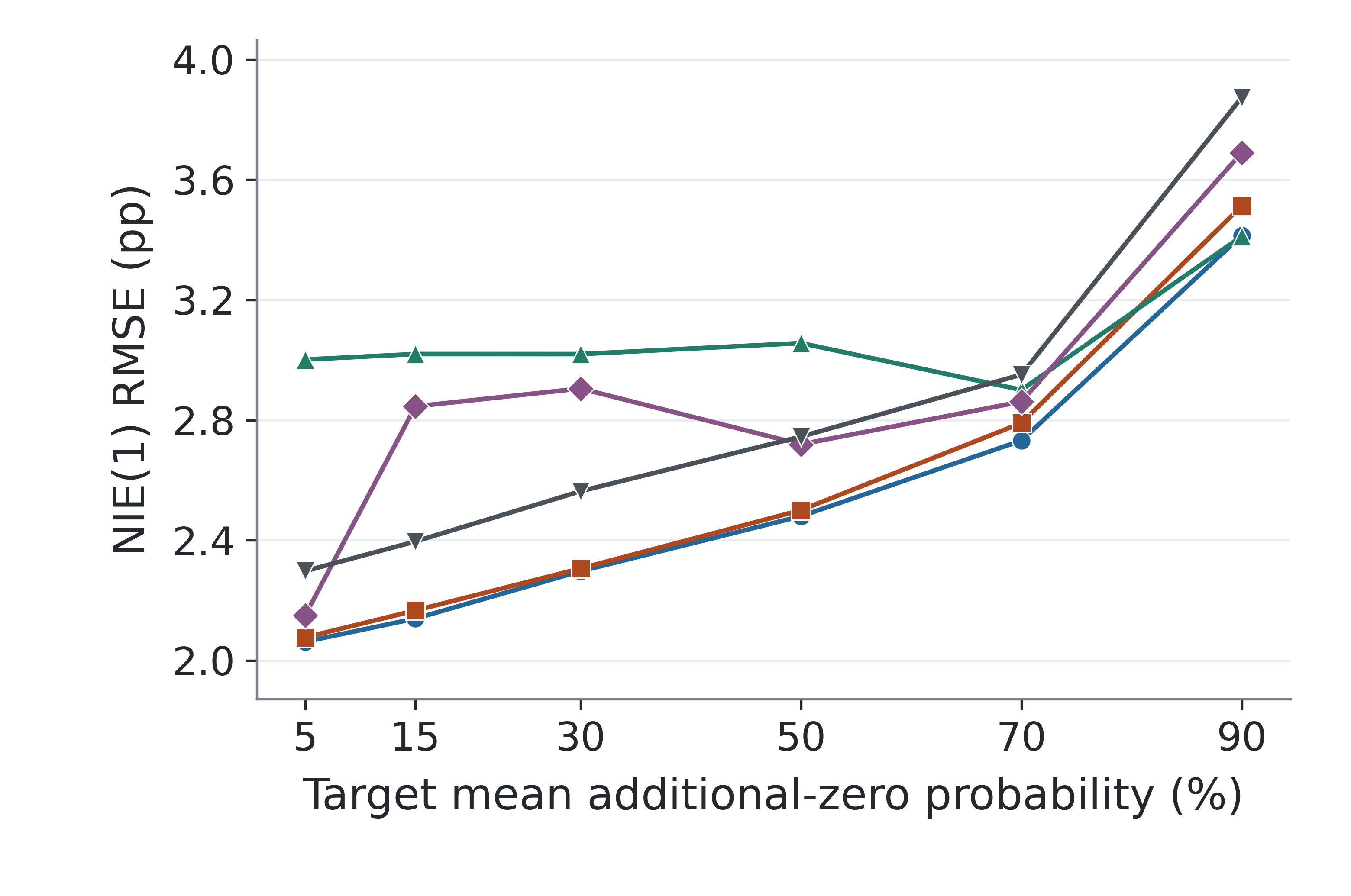}{RMSE}{fig:simulation-accuracy-rmse} \\[3pt]
\multicolumn{2}{c}{\paperpanel{.5\linewidth}{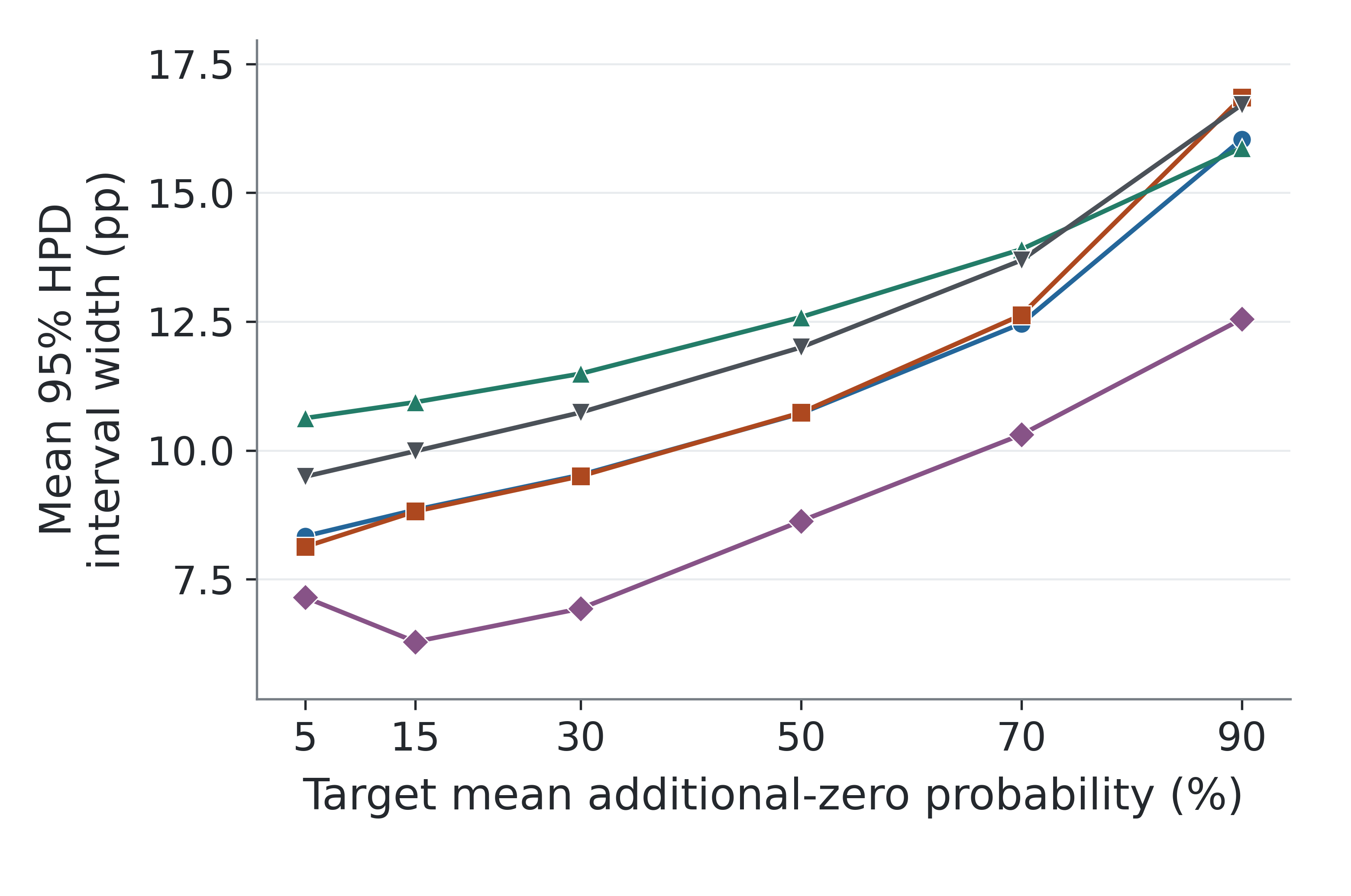}{Mean interval width}{fig:simulation-accuracy-width}}
\end{tabular}
\par\smallskip
\includegraphics[width=.94\linewidth]{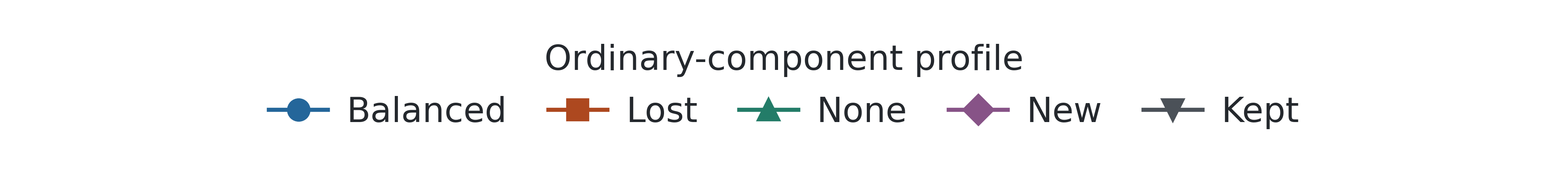}
\caption{Accuracy of classroom-specific NIE(1) estimates across simulation conditions: (a) bias, (b) root mean squared error (RMSE), and (c) mean 95\% HPD interval width. Values are in percentage points. The legend identifies the balanced, Lost-concentrated, None-concentrated, New-concentrated, and Kept-concentrated profiles of the ordinary ordinal component before additional-zero replacement.}
\label{fig:simulation-accuracy}
\end{figure}

Figure~\ref{fig:simulation-accuracy} reports the bias, RMSE, and mean 95\% HPD interval width for NIE(1). In the balanced and Lost-concentrated profiles, the absolute mean bias was below 0.30 percentage points at additional-zero targets up to 70\%. The None-concentrated profile showed positive bias up to the 70\% target, whereas the New-concentrated profile showed negative bias at all target levels. In the New-concentrated profile, the undercoverage at the 15\% and 30\% targets coincided with negative biases of approximately 2 percentage points and with relatively narrow HPD intervals, whose mean widths were 6.2883 and 6.9329 percentage points, respectively.

One possible explanation for the poorer performance of the New-concentrated profile is the limited flexibility of the fixed thresholds. A shift of the latent response distribution can accommodate concentration in the boundary categories Lost and Kept. The additional-zero component can absorb excess probability in None, although this does not imply that the true mixing probabilities are recovered. New is bounded by two finite thresholds and has no separate mixture component. Increasing its probability through changes in the latent response distribution may therefore worsen the fit to the neighboring categories and distort the recovery of the mediation contrasts. Diagnostic analyses also indicated slow mixing of the additional-zero coefficients in the New-concentrated profile at the 15\% target. This result suggests that incomplete posterior exploration may have contributed to the undercoverage in that condition.

RMSE and mean HPD interval width generally increased with the additional-zero target and reached their largest values at the 90\% target in all five profiles. For example, raising the target from 5\% to 90\% in the balanced profile increased RMSE from 2.0622 to 3.4147 percentage points and widened the mean HPD interval from 8.3357 to 16.0366 percentage points, whereas coverage remained above its nominal level. This loss of precision is consistent with the reduced ordinal information about the latent mediator at higher levels of zero inflation. Supplementary Section~\ref{supp-app:simulation-rho} gives additional results on the sensitivity of the simulated indirect contrasts to the mediator--outcome disturbance correlation.

\section{Discussion}
\label{sec:discussion}

Under the primary ordering of friendship transitions, the estimated exposure-related shifts in the latent friendship response were positive across classrooms, whereas the estimated relationship between the latent response and joint drinking differed in direction. The posterior mean of the upper-level indirect contrast was smaller than that of the direct contrast and its HPD interval included both negative and positive values. The HPD intervals of the upper-level direct and total contrasts lay above zero. The direct contrast collects the pathways from deskmate exposure to joint drinking that do not pass through the latent friendship response. The HPD interval of the classroom-specific indirect contrast excluded zero in three classrooms, with a positive contrast in two and a negative contrast in one. The upper-level contrast alone does not convey this variation. The positive exposure-related shifts are consistent with experimental findings that link seating proximity to friendship \citep{rohrer2021proximity}. Our analysis complements studies of friendship and drinking dynamics \citep{rado2024inequalities} by examining the mediating pathway at the level of student pairs.

The proposed framework formulates latent network mediation at the dyadic level by defining the exposure, the mediator, and the outcome for the same pair. The student positions are not used as mediators. Their inner product enters a continuous latent response that is measured by friendship transitions. The zero-inflated ordinal component allows persistent non-friendship to arise either from the ordinary ordinal process or from an additional-zero process. Membership in the additional-zero component remains a model-based latent classification. The hierarchical structure allows the mediation pathways to vary across classrooms while sharing information across them. Joint Bayesian estimation propagates uncertainty in the latent friendship response into the mediation contrasts. This framework can be extended to other longitudinal networks when their transition categories admit a substantively interpretable ordering.

The simulation results showed conservative interval coverage for the direct contrasts across the conditions considered. For the indirect contrasts, the balanced and Lost-concentrated profiles exhibited small mean bias across a wide range of additional-zero levels. Higher levels of zero inflation were generally accompanied by larger estimation errors and wider HPD intervals. The undercoverage in the New-concentrated profile indicates a limitation of fixing the relative threshold spacing, particularly when the latent response is concentrated in an interior category without a separate mixture component. The respective contributions of threshold misspecification and incomplete posterior exploration remain unclear. The empirical sensitivity analyses likewise show that the estimated friendship pathway depends on how friendship transitions are measured and on the assumed independence of the mediator and outcome disturbances. In the fit that exchanged the ranks of New and Kept, reported in Supplementary Section~\ref{supp-sec:empirical-sensitivity}, the exposure-related shifts were attenuated and the classroom-specific indirect estimates moved toward zero. The positive exposure-related shifts should therefore be read as conditional on the primary ordering. In the disturbance-correlation analysis, the sign of the posterior mean of the upper-level indirect contrast changed between $\rho=0$ and $\rho=0.1$. More broadly, the ordinal representation assumes that friendship formation, maintenance, and dissolution can be summarized along a common latent dimension. The proposed ordering is a working measurement specification rather than an empirically established ordering of friendship strength or change. Consequently, the estimated indirect effects represent mediation through this particular latent representation of friendship transitions and do not distinguish the potentially different mediating roles of friendship formation, maintenance, and dissolution. Future research could consider alternative measurement models, including nominal or baseline-conditional longitudinal network models, that allow these relational processes to operate through distinct pathways.

The observational design limits a causal interpretation of the estimated contrasts, which rely on the assumptions in Section~\ref{sec:assumptions}. Teacher-assigned seating does not imply random assignment and teachers may have considered characteristics that the survey did not record. The disturbance-correlation analysis holds the total contrast fixed by construction and does not address confounding of the exposure. Unmeasured factors may also influence both friendship selection and drinking \citep{shalizi2011homophily}. The temporal order of the changes in friendship and drinking between W1 and W2 is not observed. Joint drinking also does not directly measure the onset of drinking by an individual student. Additional waves or dated measures could clarify the temporal sequence. Evaluating a classroom-wide seating intervention would require an exposure mapping that incorporates changes in the other seating relationships.

A further limitation concerns the dependence among dyadic drinking outcomes. Because individual drinking indicators are shared across dyads, the factorized Bernoulli likelihood does not fully represent the dependence or the structural constraints of joint drinking \citep{aronow2015dyadic}. The simulation generates outcomes directly at the dyadic level and therefore does not assess the consequences of this dependence. Shared student effects could account for some of the remaining dependence. A joint model for the individual drinking outcomes could also preserve the structural constraints of joint drinking.

Further methodological extensions include alternative measurements of friendship transitions and more flexible threshold spacing under appropriate identification constraints. The simulation focuses on the overall level of zero inflation through a common additional-zero intercept. Recovery of the upper-level contrasts and recovery under classroom-specific additional-zero intercepts remain to be evaluated. The empirical analysis also treats the 12 classrooms from four schools as exchangeable. Data from more schools would allow school-level and classroom-level variation to be modeled separately.

The proposed framework provides a way to study mediation through longitudinal network relationships at the dyadic level while accounting for uncertainty in the latent mediator and variation across classrooms. In the RECENS application, deskmate exposure was associated with a higher latent friendship response under the primary ordering, whereas the corresponding indirect contrast for joint drinking remained uncertain.

\section*{Acknowledgements}

We extend our sincere gratitude to the editor, associate editor, and reviewers for their valuable constructive comments that significantly improved this manuscript. This research was supported by the National Research Foundation of Korea [grant numbers NRF-2021S1A3A2A03088949 and RS-2024-00333701; Basic Science Research Program awarded to IHJ]. Yoo and M. Lee contributed equally to this work as co-first authors. Correspondence should be addressed to Ick Hoon Jin, Department of Applied Statistics, Department of Statistics and Data Science, Yonsei University, Seoul, Republic of Korea. E-Mail: ijin@yonsei.ac.kr.

We acknowledge the RECENS study team, particularly K\'aroly Tak\'acs and Tam\'as Bartus as the data rights holders, and the UK Data Service for making the data available. The original data collection was funded by the Hungarian Scientific Research Fund (OTKA), grant K~81336. The UK Data Service is funded by UKRI through the Economic and Social Research Council.

\section*{Data Availability Statement}

The data used in this study are available to registered users through the UK Data Service ReShare repository (Study Number 855460; DOI: 10.5255/UKDA-SN-855460) \citep{voros2022wired}. Access is subject to the UK Data Service End User Licence and the conditions of the data collection. The authors cannot redistribute the restricted data. Code is provided at https://github.com/YooChae/hierarchical-dyadic-network-mediation.

\section*{AI Use Statement}

AI-assisted tools, including Codex (OpenAI) and Claude (Anthropic), were used to assist with code refinement, debugging, computational implementation, and verification of analytical results. They were also used to assist with language editing. The authors take full responsibility for the statistical analyses, their interpretation, and the content of the final manuscript.

\bibliographystyle{Chicago}
\bibliography{reference_1209_capfixed}

\begin{thebibliography}{}

\bibitem[\protect\citeauthoryear{Albert and Chib}{Albert and
  Chib}{1993}]{albert1993bayesian}
Albert, J.~H. and S.~Chib (1993).
\newblock Bayesian analysis of binary and polychotomous response data.
\newblock {\em Journal of the American Statistical Association\/}~{\em
  88\/}(422), 669--679.

\bibitem[\protect\citeauthoryear{Albert, Geng, and Nelson}{Albert
  et~al.}{2016}]{albert2016latent}
Albert, J.~M., C.~Geng, and S.~Nelson (2016).
\newblock Causal mediation analysis with a latent mediator.
\newblock {\em Biometrical Journal\/}~{\em 58\/}(3), 535--548.

\bibitem[\protect\citeauthoryear{Aronow and Samii}{Aronow and
  Samii}{2017}]{aronow2017estimating}
Aronow, P.~M. and C.~Samii (2017).
\newblock Estimating average causal effects under general interference, with
  application to a social network experiment.
\newblock {\em The Annals of Applied Statistics\/}~{\em 11\/}(4), 1912--1947.

\bibitem[\protect\citeauthoryear{Aronow, Samii, and Assenova}{Aronow
  et~al.}{2015}]{aronow2015dyadic}
Aronow, P.~M., C.~Samii, and V.~A. Assenova (2015).
\newblock Cluster-robust variance estimation for dyadic data.
\newblock {\em Political Analysis\/}~{\em 23\/}(4), 564--577.

\bibitem[\protect\citeauthoryear{Austin}{Austin}{2009}]{austin2009balance}
Austin, P.~C. (2009).
\newblock Balance diagnostics for comparing the distribution of baseline
  covariates between treatment groups in propensity-score matched samples.
\newblock {\em Statistics in Medicine\/}~{\em 28\/}(25), 3083--3107.

\bibitem[\protect\citeauthoryear{Bagozzi and Mukherjee}{Bagozzi and
  Mukherjee}{2012}]{bagozzi2012middle}
Bagozzi, B.~E. and B.~Mukherjee (2012).
\newblock A mixture model for middle category inflation in ordered survey
  responses.
\newblock {\em Political Analysis\/}~{\em 20\/}(3), 369--386.

\bibitem[\protect\citeauthoryear{Baron and Kenny}{Baron and
  Kenny}{1986}]{baron1986moderator}
Baron, R.~M. and D.~A. Kenny (1986).
\newblock The moderator--mediator variable distinction in social psychological
  research: Conceptual, strategic, and statistical considerations.
\newblock {\em Journal of Personality and Social Psychology\/}~{\em 51\/}(6),
  1173--1182.

\bibitem[\protect\citeauthoryear{Bauer, Preacher, and Gil}{Bauer
  et~al.}{2006}]{bauer2006conceptualizing}
Bauer, D.~J., K.~J. Preacher, and K.~M. Gil (2006).
\newblock Conceptualizing and testing random indirect effects and moderated
  mediation in multilevel models: New procedures and recommendations.
\newblock {\em Psychological Methods\/}~{\em 11\/}(2), 142--163.

\bibitem[\protect\citeauthoryear{Beek, Bronkhorst, Stark, and Akkerman}{Beek
  et~al.}{2024}]{beek2024friendship}
Beek, G.~J., L.~H. Bronkhorst, T.~H. Stark, and S.~F. Akkerman (2024).
\newblock My interests are {(Y)ours}? {A} multilevel social network analysis of
  the co-evolution of adolescents' interests and friendships.
\newblock {\em Education Sciences\/}~{\em 14\/}(12), 1388.

\bibitem[\protect\citeauthoryear{Brooks, Harris, and Spencer}{Brooks
  et~al.}{2012}]{brooks2012inflated}
Brooks, R., M.~N. Harris, and C.~Spencer (2012).
\newblock Inflated ordered outcomes.
\newblock {\em Economics Letters\/}~{\em 117\/}(3), 683--686.

\bibitem[\protect\citeauthoryear{Burk, van~der Vorst, Kerr, and Stattin}{Burk
  et~al.}{2012}]{burk2012alcohol}
Burk, W.~J., H.~van~der Vorst, M.~Kerr, and H.~Stattin (2012).
\newblock Alcohol use and friendship dynamics: Selection and socialization in
  early-, middle-, and late-adolescent peer networks.
\newblock {\em Journal of Studies on Alcohol and Drugs\/}~{\em 73\/}(1),
  89--98.

\bibitem[\protect\citeauthoryear{Casiraghi and Andres}{Casiraghi and
  Andres}{2025}]{casiraghi2025empirical}
Casiraghi, G. and G.~Andres (2025).
\newblock Empirical networks are sparse: Enhancing multiedge models with
  zero-inflation.
\newblock {\em PNAS Nexus\/}~{\em 4\/}(1), pgaf001.

\bibitem[\protect\citeauthoryear{Che, Jin, and Zhang}{Che
  et~al.}{2021}]{che2021network}
Che, C., I.~H. Jin, and Z.~Zhang (2021).
\newblock Network mediation analysis using model-based eigenvalue
  decomposition.
\newblock {\em Structural Equation Modeling: A Multidisciplinary
  Journal\/}~{\em 28\/}(1), 148--161.

\bibitem[\protect\citeauthoryear{Cheadle, Stevens, Williams, and
  Goosby}{Cheadle et~al.}{2013}]{cheadle2013alcohol}
Cheadle, J.~E., M.~Stevens, D.~T. Williams, and B.~J. Goosby (2013).
\newblock The differential contributions of teen drinking homophily to new and
  existing friendships: An empirical assessment of assortative and proximity
  selection mechanisms.
\newblock {\em Social Science Research\/}~{\em 42\/}(5), 1297--1310.

\bibitem[\protect\citeauthoryear{Chen and Shao}{Chen and
  Shao}{1999}]{chen1999monte}
Chen, M.-H. and Q.-M. Shao (1999).
\newblock {Monte Carlo} estimation of {Bayesian} credible and {HPD} intervals.
\newblock {\em Journal of Computational and Graphical Statistics\/}~{\em
  8\/}(1), 69--92.

\bibitem[\protect\citeauthoryear{Di~Maria, Abbruzzo, and Lovison}{Di~Maria
  et~al.}{2022}]{di2022networks}
Di~Maria, C., A.~Abbruzzo, and G.~Lovison (2022).
\newblock Networks as mediating variables: A {Bayesian} latent space approach.
\newblock {\em Statistical Methods \& Applications\/}~{\em 31\/}(4),
  1015--1035.

\bibitem[\protect\citeauthoryear{Duxbury}{Duxbury}{2024}]{duxbury2024micromacro}
Duxbury, S.~W. (2024).
\newblock Micro-macro mediation analysis in social networks.
\newblock {\em Sociological Methodology\/}~{\em 54\/}(2), 269--299.

\bibitem[\protect\citeauthoryear{Field and Welsh}{Field and
  Welsh}{2007}]{field2007bootstrapping}
Field, C.~A. and A.~H. Welsh (2007).
\newblock Bootstrapping clustered data.
\newblock {\em Journal of the Royal Statistical Society: Series B (Statistical
  Methodology)\/}~{\em 69\/}(3), 369--390.

\bibitem[\protect\citeauthoryear{Gelfand and Smith}{Gelfand and
  Smith}{1990}]{gelfand1990sampling}
Gelfand, A.~E. and A.~F.~M. Smith (1990).
\newblock Sampling-based approaches to calculating marginal densities.
\newblock {\em Journal of the American Statistical Association\/}~{\em
  85\/}(410), 398--409.

\bibitem[\protect\citeauthoryear{Gelman, Meng, and Stern}{Gelman
  et~al.}{1996}]{gelman1996posterior}
Gelman, A., X.-L. Meng, and H.~Stern (1996).
\newblock Posterior predictive assessment of model fitness via realized
  discrepancies.
\newblock {\em Statistica Sinica\/}~{\em 6\/}(4), 733--760.

\bibitem[\protect\citeauthoryear{Giletta, Scholte, Prinstein, Engels,
  Rabaglietti, and Burk}{Giletta et~al.}{2012}]{giletta2012friendship}
Giletta, M., R.~H.~J. Scholte, M.~J. Prinstein, R.~C. M.~E. Engels,
  E.~Rabaglietti, and W.~J. Burk (2012).
\newblock Friendship context matters: Examining the domain specificity of
  alcohol and depression socialization among adolescents.
\newblock {\em Journal of Abnormal Child Psychology\/}~{\em 40\/}(7),
  1027--1043.

\bibitem[\protect\citeauthoryear{Harris and Zhao}{Harris and
  Zhao}{2007}]{harris2007zero}
Harris, M.~N. and X.~Zhao (2007).
\newblock A zero-inflated ordered probit model, with an application to
  modelling tobacco consumption.
\newblock {\em Journal of Econometrics\/}~{\em 141\/}(2), 1073--1099.

\bibitem[\protect\citeauthoryear{Hastings}{Hastings}{1970}]{hastings1970monte}
Hastings, W.~K. (1970).
\newblock {Monte Carlo} sampling methods using {Markov} chains and their
  applications.
\newblock {\em Biometrika\/}~{\em 57\/}(1), 97--109.

\bibitem[\protect\citeauthoryear{Hayes, Fredrickson, and Levin}{Hayes
  et~al.}{2025}]{hayes2025estimating}
Hayes, A., M.~M. Fredrickson, and K.~Levin (2025).
\newblock Estimating network-mediated causal effects via principal components
  network regression.
\newblock {\em Journal of Machine Learning Research\/}~{\em 26\/}(13), 1--99.

\bibitem[\protect\citeauthoryear{Hoff}{Hoff}{2005}]{hoff2005bilinear}
Hoff, P.~D. (2005).
\newblock Bilinear mixed-effects models for dyadic data.
\newblock {\em Journal of the American Statistical Association\/}~{\em
  100\/}(469), 286--295.

\bibitem[\protect\citeauthoryear{Hoff}{Hoff}{2009}]{hoff2009multiplicative}
Hoff, P.~D. (2009).
\newblock Multiplicative latent factor models for description and prediction of
  social networks.
\newblock {\em Computational and Mathematical Organization Theory\/}~{\em
  15\/}(4), 261--272.

\bibitem[\protect\citeauthoryear{Hoff, Raftery, and Handcock}{Hoff
  et~al.}{2002}]{hoff2002latent}
Hoff, P.~D., A.~E. Raftery, and M.~S. Handcock (2002).
\newblock Latent space approaches to social network analysis.
\newblock {\em Journal of the American Statistical Association\/}~{\em
  97\/}(460), 1090--1098.

\bibitem[\protect\citeauthoryear{Hudgens and Halloran}{Hudgens and
  Halloran}{2008}]{hudgens2008toward}
Hudgens, M.~G. and M.~E. Halloran (2008).
\newblock Toward causal inference with interference.
\newblock {\em Journal of the American Statistical Association\/}~{\em
  103\/}(482), 832--842.

\bibitem[\protect\citeauthoryear{Imai, Keele, and Tingley}{Imai
  et~al.}{2010}]{imai2010general}
Imai, K., L.~Keele, and D.~Tingley (2010).
\newblock A general approach to causal mediation analysis.
\newblock {\em Psychological Methods\/}~{\em 15\/}(4), 309--334.

\bibitem[\protect\citeauthoryear{Imai, Keele, and Yamamoto}{Imai
  et~al.}{2010}]{imai2010identification}
Imai, K., L.~Keele, and T.~Yamamoto (2010).
\newblock Identification, inference and sensitivity analysis for causal
  mediation effects.
\newblock {\em Statistical Science\/}~{\em 25\/}(1), 51--71.

\bibitem[\protect\citeauthoryear{Keil, Daza, Engel, Buckley, and Edwards}{Keil
  et~al.}{2018}]{keil2018bayesian}
Keil, A.~P., E.~J. Daza, S.~M. Engel, J.~P. Buckley, and J.~K. Edwards (2018).
\newblock A {Bayesian} approach to the g-formula.
\newblock {\em Statistical Methods in Medical Research\/}~{\em 27\/}(10),
  3183--3204.

\bibitem[\protect\citeauthoryear{Krivitsky and Handcock}{Krivitsky and
  Handcock}{2014}]{krivitsky2014separable}
Krivitsky, P.~N. and M.~S. Handcock (2014).
\newblock A separable model for dynamic networks.
\newblock {\em Journal of the Royal Statistical Society: Series B (Statistical
  Methodology)\/}~{\em 76\/}(1), 29--46.

\bibitem[\protect\citeauthoryear{Lambert}{Lambert}{1992}]{lambert1992zero}
Lambert, D. (1992).
\newblock Zero-inflated {Poisson} regression, with an application to defects in
  manufacturing.
\newblock {\em Technometrics\/}~{\em 34\/}(1), 1--14.

\bibitem[\protect\citeauthoryear{Light, Greenan, Rusby, Nies, and
  Snijders}{Light et~al.}{2013}]{light2013onset}
Light, J.~M., C.~C. Greenan, J.~C. Rusby, K.~M. Nies, and T.~A.~B. Snijders
  (2013).
\newblock Onset to first alcohol use in early adolescence: A network diffusion
  model.
\newblock {\em Journal of Research on Adolescence\/}~{\em 23\/}(3), 487--499.

\bibitem[\protect\citeauthoryear{Liu, Jin, Zhang, and Yuan}{Liu
  et~al.}{2021}]{liu2021social}
Liu, H., I.~H. Jin, Z.~Zhang, and Y.~Yuan (2021).
\newblock Social network mediation analysis: A latent space approach.
\newblock {\em Psychometrika\/}~{\em 86\/}(1), 272--298.

\bibitem[\protect\citeauthoryear{Liu, Ligmann-Zielinska, Frank, Grady, and
  Vojnovic}{Liu et~al.}{2021}]{liu2021physical}
Liu, W., A.~Ligmann-Zielinska, K.~Frank, S.~C. Grady, and I.~Vojnovic (2021).
\newblock High school students' friendship network, physical activity and
  residential locations -- {A} stochastic actor based model.
\newblock {\em Computational Urban Science\/}~{\em 1}, 13.

\bibitem[\protect\citeauthoryear{Lu, Rastelli, and Friel}{Lu
  et~al.}{2026}]{lu2026zeroinflated}
Lu, C., R.~Rastelli, and N.~Friel (2026).
\newblock A zero-inflated {Poisson} latent position cluster model.
\newblock {\em Network Science\/}~{\em 14}, e2.

\bibitem[\protect\citeauthoryear{MacKinnon, Fairchild, and Fritz}{MacKinnon
  et~al.}{2007}]{mackinnon2007mediation}
MacKinnon, D.~P., A.~J. Fairchild, and M.~S. Fritz (2007).
\newblock Mediation analysis.
\newblock {\em Annual Review of Psychology\/}~{\em 58}, 593--614.

\bibitem[\protect\citeauthoryear{Morris, White, and Crowther}{Morris
  et~al.}{2019}]{morris2019using}
Morris, T.~P., I.~R. White, and M.~J. Crowther (2019).
\newblock Using simulation studies to evaluate statistical methods.
\newblock {\em Statistics in Medicine\/}~{\em 38\/}(11), 2074--2102.

\bibitem[\protect\citeauthoryear{Muth{\'e}n and Asparouhov}{Muth{\'e}n and
  Asparouhov}{2015}]{muthen2015causal}
Muth{\'e}n, B. and T.~Asparouhov (2015).
\newblock Causal effects in mediation modeling: An introduction with
  applications to latent variables.
\newblock {\em Structural Equation Modeling: A Multidisciplinary
  Journal\/}~{\em 22\/}(1), 12--23.

\bibitem[\protect\citeauthoryear{Ogburn, Sofrygin, D{\'i}az, and van~der
  Laan}{Ogburn et~al.}{2024}]{ogburn2024causal}
Ogburn, E.~L., O.~Sofrygin, I.~D{\'i}az, and M.~J. van~der Laan (2024).
\newblock Causal inference for social network data.
\newblock {\em Journal of the American Statistical Association\/}~{\em
  119\/}(545), 597--611.

\bibitem[\protect\citeauthoryear{Osgood, Ragan, Wallace, Gest, Feinberg, and
  Moody}{Osgood et~al.}{2013}]{osgood2013peers}
Osgood, D.~W., D.~T. Ragan, L.~Wallace, S.~D. Gest, M.~E. Feinberg, and
  J.~Moody (2013).
\newblock Peers and the emergence of alcohol use: Influence and selection
  processes in adolescent friendship networks.
\newblock {\em Journal of Research on Adolescence\/}~{\em 23\/}(3), 500--512.

\bibitem[\protect\citeauthoryear{Park and Kaplan}{Park and
  Kaplan}{2015}]{park2015bayesian}
Park, S. and D.~Kaplan (2015).
\newblock Bayesian causal mediation analysis for group randomized designs with
  homogeneous and heterogeneous effects: Simulation and case study.
\newblock {\em Multivariate Behavioral Research\/}~{\em 50\/}(3), 316--333.

\bibitem[\protect\citeauthoryear{Paul and O'Malley}{Paul and
  O'Malley}{2013}]{paul2013bayesian}
Paul, S. and A.~J. O'Malley (2013).
\newblock Hierarchical longitudinal models of relationships in social networks.
\newblock {\em Journal of the Royal Statistical Society: Series C (Applied
  Statistics)\/}~{\em 62\/}(5), 705--722.

\bibitem[\protect\citeauthoryear{Pearl}{Pearl}{2001}]{pearl2001direct}
Pearl, J. (2001).
\newblock Direct and indirect effects.
\newblock In J.~S. Breese and D.~Koller (Eds.), {\em Proceedings of the
  {Seventeenth Conference on Uncertainty in Artificial Intelligence}}, pp.\
  411--420. Morgan Kaufmann.

\bibitem[\protect\citeauthoryear{Polson, Scott, and Windle}{Polson
  et~al.}{2013}]{polson2013bayesian}
Polson, N.~G., J.~G. Scott, and J.~Windle (2013).
\newblock Bayesian inference for logistic models using {P\'olya--Gamma} latent
  variables.
\newblock {\em Journal of the American Statistical Association\/}~{\em
  108\/}(504), 1339--1349.

\bibitem[\protect\citeauthoryear{Rad{\'o}, Kisfalusi, Laverty, van Lenthe,
  Been, and Tak{\'a}cs}{Rad{\'o} et~al.}{2024}]{rado2024inequalities}
Rad{\'o}, M.~K., D.~Kisfalusi, A.~A. Laverty, F.~J. van Lenthe, J.~V. Been, and
  K.~Tak{\'a}cs (2024).
\newblock Socio-economic inequalities in smoking and drinking in adolescence:
  Assessment of social network dynamics.
\newblock {\em Addiction\/}~{\em 119\/}(3), 488--498.

\bibitem[\protect\citeauthoryear{Robins}{Robins}{1986}]{robins1986new}
Robins, J.~M. (1986).
\newblock A new approach to causal inference in mortality studies with a
  sustained exposure period---{A}pplication to control of the healthy worker
  survivor effect.
\newblock {\em Mathematical Modelling\/}~{\em 7\/}(9--12), 1393--1512.

\bibitem[\protect\citeauthoryear{Robins and Greenland}{Robins and
  Greenland}{1992}]{robins1992identifiability}
Robins, J.~M. and S.~Greenland (1992).
\newblock Identifiability and exchangeability for direct and indirect effects.
\newblock {\em Epidemiology\/}~{\em 3\/}(2), 143--155.

\bibitem[\protect\citeauthoryear{Rohrer, Keller, and Elwert}{Rohrer
  et~al.}{2021}]{rohrer2021proximity}
Rohrer, J.~M., T.~Keller, and F.~Elwert (2021).
\newblock Proximity can induce diverse friendships: A large randomized
  classroom experiment.
\newblock {\em PLOS ONE\/}~{\em 16\/}(8), e0255097.

\bibitem[\protect\citeauthoryear{Schaefer, Van~Woerden, Hruschka, and
  Bruening}{Schaefer et~al.}{2021}]{schaefer2021friendship}
Schaefer, D.~R., I.~Van~Woerden, D.~Hruschka, and M.~Bruening (2021).
\newblock Finding and keeping friends in college and their influence on alcohol
  use: A network analysis.
\newblock {\em Journal of Studies on Alcohol and Drugs\/}~{\em 82\/}(1),
  121--131.

\bibitem[\protect\citeauthoryear{Sewell and Chen}{Sewell and
  Chen}{2015}]{sewell2015latent}
Sewell, D.~K. and Y.~Chen (2015).
\newblock Latent space models for dynamic networks.
\newblock {\em Journal of the American Statistical Association\/}~{\em
  110\/}(512), 1646--1657.

\bibitem[\protect\citeauthoryear{Shalizi and Thomas}{Shalizi and
  Thomas}{2011}]{shalizi2011homophily}
Shalizi, C.~R. and A.~C. Thomas (2011).
\newblock Homophily and contagion are generically confounded in observational
  social network studies.
\newblock {\em Sociological Methods \& Research\/}~{\em 40\/}(2), 211--239.

\bibitem[\protect\citeauthoryear{Steglich, Snijders, and Pearson}{Steglich
  et~al.}{2010}]{steglich2010dynamic}
Steglich, C., T.~A.~B. Snijders, and M.~Pearson (2010).
\newblock Dynamic networks and behavior: Separating selection from influence.
\newblock {\em Sociological Methodology\/}~{\em 40\/}(1), 329--393.

\bibitem[\protect\citeauthoryear{Sweet}{Sweet}{2019}]{sweet2019modeling}
Sweet, T.~M. (2019).
\newblock Modeling social networks as mediators: A mixed membership stochastic
  blockmodel for mediation.
\newblock {\em Journal of Educational and Behavioral Statistics\/}~{\em
  44\/}(2), 210--240.

\bibitem[\protect\citeauthoryear{Sweet and Adhikari}{Sweet and
  Adhikari}{2022}]{sweet2022hierarchical}
Sweet, T.~M. and S.~Adhikari (2022).
\newblock A hierarchical latent space network model for mediation.
\newblock {\em Network Science\/}~{\em 10\/}(2), 113--130.

\bibitem[\protect\citeauthoryear{Sweet, Thomas, and Junker}{Sweet
  et~al.}{2013}]{sweet2013hierarchical}
Sweet, T.~M., A.~C. Thomas, and B.~W. Junker (2013).
\newblock Hierarchical network models for education research: Hierarchical
  latent space models.
\newblock {\em Journal of Educational and Behavioral Statistics\/}~{\em
  38\/}(3), 295--318.

\bibitem[\protect\citeauthoryear{VanderWeele and Vansteelandt}{VanderWeele and
  Vansteelandt}{2010}]{vanderweele2010odds}
VanderWeele, T.~J. and S.~Vansteelandt (2010).
\newblock Odds ratios for mediation analysis for a dichotomous outcome.
\newblock {\em American Journal of Epidemiology\/}~{\em 172\/}(12), 1339--1348.

\bibitem[\protect\citeauthoryear{Varacca}{Varacca}{2025}]{varacca2025latently}
Varacca, A. (2025).
\newblock Latently mediating: A {Bayesian} take on causal mediation analysis
  with structured survey data.
\newblock {\em Multivariate Behavioral Research\/}~{\em 60\/}(2), 305--327.
\newblock First published online 18 November 2024.

\bibitem[\protect\citeauthoryear{Vehtari, Gelman, Simpson, Carpenter, and
  B{\"u}rkner}{Vehtari et~al.}{2021}]{vehtari2021rank}
Vehtari, A., A.~Gelman, D.~Simpson, B.~Carpenter, and P.-C. B{\"u}rkner (2021).
\newblock Rank-normalization, folding, and localization: An improved
  {$\widehat{R}$} for assessing convergence of {MCMC} (with discussion).
\newblock {\em Bayesian Analysis\/}~{\em 16\/}(2), 667--718.

\bibitem[\protect\citeauthoryear{V{\"o}r{\"o}s, Boda, Csaba, Kisfalusi,
  Rad{\'o}, Varga, and Tak{\'a}cs}{V{\"o}r{\"o}s
  et~al.}{2024}]{voros2024studying}
V{\"o}r{\"o}s, A., Z.~Boda, Z.~L. Csaba, D.~Kisfalusi, M.~Rad{\'o}, K.~Varga,
  and K.~Tak{\'a}cs (2024).
\newblock Studying school communities as multiplex dynamic networks: The
  {``RECENS Wired into Each Other''} dataset, 2010--2013.
\newblock {\em Connections\/}~{\em 44\/}(1), 246--251.

\bibitem[\protect\citeauthoryear{V{\"o}r{\"o}s, Boda, N{\'e}ray, P{\'a}l,
  Kisfalusi, Samu, Vit, Rad{\'o}, Habsz, Csaba, L{\H{o}}rincz,
  Mand{\'a}csk{\'o}, Panyik, Varga, Mezei, Makovi, Boldvai-Pethes, Havelda,
  Bartus, and Tak{\'a}cs}{V{\"o}r{\"o}s et~al.}{2022}]{voros2022wired}
V{\"o}r{\"o}s, A., Z.~Boda, B.~N{\'e}ray, J.~P{\'a}l, D.~Kisfalusi, F.~Samu,
  E.~Vit, M.~Rad{\'o}, L.~Habsz, Z.~Csaba, L.~L{\H{o}}rincz,
  E.~Mand{\'a}csk{\'o}, B.~Panyik, K.~Varga, G.~Mezei, K.~Makovi,
  L.~Boldvai-Pethes, A.~Havelda, T.~Bartus, and K.~Tak{\'a}cs (2022).
\newblock {Wired into Each Other}: Network dynamics of adolescents in
  {Hungarian} secondary schools, 2010--2013.
\newblock UK Data Service, Data Collection.
\newblock Study Number 855460. DOI: 10.5255/UKDA-SN-855460.

\bibitem[\protect\citeauthoryear{Yuan and MacKinnon}{Yuan and
  MacKinnon}{2009}]{yuan2009bayesian}
Yuan, Y. and D.~P. MacKinnon (2009).
\newblock Bayesian mediation analysis.
\newblock {\em Psychological Methods\/}~{\em 14\/}(4), 301--322.

\end{thebibliography}

\ifcombinesupp
  \clearpage
  \subfile{supplementary}
\fi

\end{document}